\documentclass[10pt,aps,prl,twocolumn,superscriptaddress,nofootinbib,floatfix]{revtex4-2}

\usepackage[T1]{fontenc}
\usepackage[utf8]{inputenc}
\usepackage{amsmath,amssymb,amsfonts}
\usepackage{graphicx}
\usepackage{booktabs}
\usepackage{xcolor}
\usepackage[colorlinks=true,citecolor=blue,linkcolor=blue,urlcolor=blue]{hyperref}
\usepackage{amsthm}   
\usepackage{booktabs}

\newcommand{\pol}{\operatorname{pol}}
\newcommand{\Tr}{\operatorname{Tr}}

\DeclareMathOperator{\artanh}{artanh}
\DeclareMathOperator{\diag}{diag}

\newcommand{\id}{\mathrm{id}}
\newcommand{\dd}{\mathrm{d}}

\newtheorem{proposition}{Proposition}
\newtheorem{corollary}{Corollary}

\theoremstyle{remark}

\begin{document}

\title{Self-Consistent Quantum Bayes Neurons}

\author{Gabriel Escrig}
\email{gescrig@ucm.es}
\affiliation{Departamento de F\'isica Te\'orica, Universidad Complutense de Madrid, 28040 Madrid, Spain}

\author{Miguel A. Martin-Delgado}
\email{mardel@ucm.es}
\affiliation{Departamento de F\'isica Te\'orica, Universidad Complutense de Madrid, 28040 Madrid, Spain}
\affiliation{Center for Quantum Information and Quantum Technology, Universidad Polit\'ecnica de Madrid, 28040 Madrid, Spain}

\begin{abstract}
We introduce a quantum neuron whose activation is not a postulated scalar nonlinearity but a self-consistent Bayesian retrodiction. Starting from the noncommutative minimum-change rule of quantum Bayesian inference, we show that it factorizes into a fixed Petz recovery map and an Uhlmann unitary that aligns a reference state with the model prediction; when the reference is the input itself, this unitary becomes a state-controlled gate, $N(\sigma)=\mathrm{Petz}(U_\sigma\sigma U_\sigma^\dagger)$, which is the entire source of nonlinearity. The neuron is linear on commuting evidence and admits a single-copy heralded implementation on pure evidence, whereas no protocol with a bounded number of copies is exact on an explicit mixed-qubit family. Bosonic Gaussian states make the neuron exactly solvable: it closes in covariance space, where $U_\sigma$ is represented by a real symplectic matrix $S_\sigma$ computable in closed form from the input covariance. With an identity model channel, it becomes a covariance-controlled squeezer. Homodyne estimation and feedforward implement this activation at finite precision without success postselection or non-Gaussian gates. We prove that fixed Gaussian networks with an affine readout of second moments give decision functions affine in the input covariance, whereas the neuron generates non-affine ones. A two-neuron layer surpasses a learned affine baseline on squeezing-detection and XOR tasks, with all control and readout copies counted. The activation is thus derived rather than engineered, and its quantum output can feed further quantum layers.
\end{abstract}

\maketitle

\textit{Introduction.---}
Classical artificial neurons derive their expressive power from a nonlinear activation function~\cite{Cybenko1989,Hornik1989,Leshno1993}. A quantum analogue of this ingredient is not straightforward. Unitary evolution is linear in the density operator, so a nonlinear state-to-state activation cannot be a fixed single-copy quantum channel~\cite{Holmes2023Nonlinear}. Several proposals address this difficulty: variational quantum circuits~\cite{FarhiNeven2018,SchuldBocharovSvoreWiebe2020,Cerezo2021VQA}, repeat-until-success neurons~\cite{CaoGuerreschiAspuruGuzik2017,YanQiCui2020,Moreira2023RUS}, open-system neurons~\cite{Beer2020,Sharma2022}, and continuous-variable (CV) quantum neural networks~\cite{ArrazolaSchuldKilloranQuesadaLloydBromley2019}. Here we seek a trainable state-to-state neuron whose nonlinear activation is derived from an inference principle rather than supplied as a separate circuit ansatz, and whose quantum output can be fed into the next quantum layer.

\begin{figure}[tp]
  \centering
  \includegraphics[width=\columnwidth]{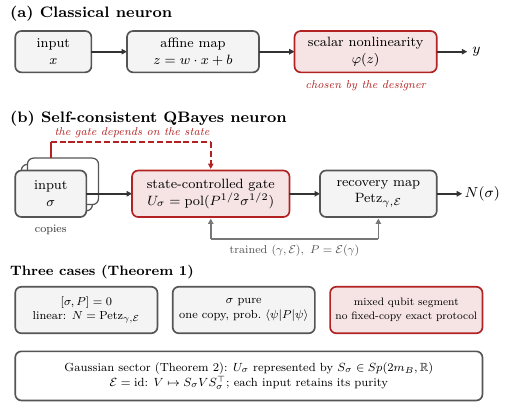}
  \caption{Classical and self-consistent QBayes neurons. (a) A classical neuron applies a fixed nonlinearity $\varphi$ (red) after a trained affine map. (b) The QBayes neuron applies the Uhlmann unitary $U_\sigma$, which aligns the input $\sigma$ with the prediction $P$, and then the Petz recovery map. Its only nonlinearity is the dependence of the gate on the state (red, dashed), supplied in general by independent copies of $\sigma$. Bottom: Theorems~1 and~2 in brief ($V$, input covariance).}
  \label{fig:concept}
\end{figure}

In this work we construct such a neuron from quantum Bayesian inference. Our starting point is the noncommutative minimum-change rule of Bai, Buscemi, and Scarani (BBS)~\cite{BaiBuscemiScarani2024}. Given a prior $\gamma$ and a channel $\mathcal E$, it updates $\gamma$ when the observed evidence $\sigma$ disagrees with the prediction $\mathcal E(\gamma)$. The rule is linear in the evidence and nonlinear in a reference state $\tau$ that fixes the update, and it reduces to the Petz recovery map~\cite{Petz1986,AwOnggadinataKaszlikowskiScarani2023} when $[\tau,\mathcal E(\gamma)]=0$. Our key observation is that, when both roles are played by the same state---a case BBS noted but left open~\cite{BaiBuscemiScarani2024}---the update becomes a neural activation. The resulting map $\sigma\mapsto N(\sigma)$ can be nonlinear in the input. Figure~\ref{fig:concept} compares the construction with a classical perceptron. Instead of an affine map followed by a scalar nonlinearity, the neuron applies a fixed Bayesian recovery map preceded by a unitary that depends on the input itself, in the spirit of the attention~\cite{Vaswani2017} and gating~\cite{HochreiterSchmidhuber1997} mechanisms of the form $y=W(x)\,x$.

Nonlinearity costs copies, not modified quantum dynamics: independent copies of $\sigma$ control the unitary, while the processed copy stays quantum and can feed the next layer. By Theorem~1, the price is zero on commuting inputs, where the neuron is linear, a single copy per heralded attempt on pure inputs, and possibly unboundedly many copies on mixed, noncommuting ones.

The nonlinearity is not a sigmoid introduced by hand. The definition is not restricted to Gaussian states; the Gaussian sector makes its structure explicit. With an identity channel, the neuron becomes a covariance-controlled squeezer that conserves the symplectic spectrum. For one mode, a sigmoid-like activation emerges: the response to a squeezing mismatch saturates, with a gain set by the purities of input and prior. The resulting Gaussian controller is classically simulable~\cite{Bartlett2002,OhLim2025}.
A perceptron is nonlinear in a classical vector; the CV networks of Ref.~\cite{ArrazolaSchuldKilloranQuesadaLloydBromley2019} use a non-Gaussian gate, which is nonlinear in the quadratures but, like any quantum channel, linear in the state. Here every gate is Gaussian, and the nonlinearity lives in the state itself, which selects its own gate through copies and feedforward.

\textit{Definition (self-consistent QBayes neuron).---} First consider finite-dimensional spaces. Let $\gamma>0$ be a prior (the trainable template) on the Hilbert space $\mathcal H_A$ of the modeled system $A$, ${\mathcal E:\mathcal B(\mathcal H_A)\to\mathcal B(\mathcal H_B)}$ a channel to the system $B$ on which the evidence $\sigma$ is observed, and $P:=\mathcal E(\gamma)>0$ its prediction, with $P=\gamma$ for $\mathcal E=\mathrm{id}$. For a reference $\tau>0$, the BBS update of $\sigma$ is $R_\tau(\sigma):=\gamma^{1/2}\mathcal E^\dagger(D_\tau\sigma D_\tau^\dagger)\gamma^{1/2}$ with $D_\tau:=\tau^{1/2}(\tau^{1/2}P\tau^{1/2})^{-1/2}$~\cite{BaiBuscemiScarani2024}. Writing $X_\tau:=P^{1/2}\tau^{1/2}$ and $U_\tau:=\pol(X_\tau)=X_\tau|X_\tau|^{-1}$ for the unitary factor of its polar decomposition, one finds the factorization $D_\tau=P^{-1/2}U_\tau$, hence
\begin{equation}
\begin{split}
  R_\tau(\sigma)&=\mathrm{Petz}_{\gamma,\mathcal E}\!\left(U_\tau\sigma U_\tau^\dagger\right),\\
  \mathrm{Petz}_{\gamma,\mathcal E}(\omega)&:=\gamma^{1/2}\mathcal E^\dagger\!\left(P^{-1/2}\omega P^{-1/2}\right)\gamma^{1/2}.
\end{split}
  \label{eq:factorization}
\end{equation}

The reference enters only through the unitary $U_\tau$, which is the Uhlmann unitary realizing the fidelity between $P$ and $\tau$~\cite{Uhlmann1976}; it is the identity if and only if $[\tau,P]=0$, and a fixed $\tau$ can always be absorbed into the channel, so as a trainable weight it is redundant. The self-consistent QBayes neuron is obtained by identifying the reference with the evidence,
\begin{equation}
  N(\sigma):=R_\sigma(\sigma)
  =\mathrm{Petz}_{\gamma,\mathcal E}\!\left(U_\sigma\sigma U_\sigma^\dagger\right),
  \label{eq:neuron}
\end{equation}
with $U_\sigma=\pol(P^{1/2}\sigma^{1/2})$. For singular $\sigma$, extend the polar isometry from its support to a unitary; $N(\sigma)$ is independent of that extension. The trainable parameters $\gamma$ and $\mathcal E$ play the role of weights in both factors of Eq.~\eqref{eq:neuron}: through $P$ they shape the gate $U_\sigma$, and they fix the linear recovery map $\mathrm{Petz}_{\gamma,\mathcal E}$. The activation is the dependence of $U_\sigma$ on $\sigma$. For $\mathcal E=\mathrm{id}$, $\mathrm{Petz}_{\gamma,\mathrm{id}}=\mathrm{id}$, so the whole neuron is the trained gate, $N(\sigma)=U_\sigma\sigma U_\sigma^\dagger$. Equation~\eqref{eq:neuron} returns a positive, unit-trace state, and $N(\sigma)$ is the posterior on $A$ retrodicted after aligning the observed evidence with the prediction. Training selects $(\gamma,\mathcal E)$ on calibration data; inference applies the frozen neuron to new inputs from the same physical family. A layer applies several neurons with different templates to independent input copies, producing a joint quantum output that can feed a subsequent layer or a final readout.

\textit{Theorem 1 (exact realization and a finite-copy obstruction).---} (a) If $[\sigma,P]=0$, then $N(\sigma)=\mathrm{Petz}_{\gamma,\mathcal E}(\sigma)$; on the convex set of states commuting with $P$, the neuron is linear. (b) If $\sigma=|\psi\rangle\langle\psi|$ is pure, then $N(\sigma)=M(\sigma)/\langle\psi|P|\psi\rangle$ with $M(\omega):=\gamma^{1/2}\mathcal E^\dagger(\omega)\gamma^{1/2}$; since $M$ is completely positive and trace nonincreasing, this regime is implemented on a single copy by a quantum instrument that succeeds with probability $\langle\psi|P|\psi\rangle$. (c) If $\sigma$ is mixed and $[\sigma,P]\neq0$, $N$ can be non-rational in $\sigma$: for $\mathcal E=\mathrm{id}$, $\gamma=P=\mathrm{diag}(a,1-a)$ with $0<a<1$, $a\neq\frac12$, and $\sigma(t):=(1-t)|0\rangle\langle0|+t|+\rangle\langle+|$, $0<t<1$, where $|+\rangle:=(|0\rangle+|1\rangle)/\sqrt2$, $N(\sigma(t))$ is not rational in $t$, and no deterministic or postselected protocol with a fixed finite upper bound on its number of input copies implements $N$ exactly throughout the segment.

The proof is given in Appendix~\ref{sec:exact}. The three cases form a hierarchy: in (a) the neuron is linear, a fixed channel; in (b) it is rational, a single-copy postselected instrument; in (c) the activation is non-rational, which no bounded-copy protocol reproduces exactly. In (c), the output Bloch coordinate $x(t):=2\,\mathrm{Re}\,N(\sigma(t))_{01}$ contains the radical $\sqrt{t(1-t)}$, which cancels only for $a=\frac12$, where $N$ is the identity; its closed form is given in Appendix~\ref{sec:exact}. A fixed-$k$ instrument is linear on $\sigma(t)^{\otimes k}$, so its unnormalized output entries are polynomials of degree at most $k$ in $t$ and its postselected entries are ratios of such polynomials. This rules out the non-rational $x(t)$, including for $k=1$, a constraint familiar from quantum Bernoulli factories~\cite{DaleJenningsRudolph2015,JiangZhangSun2018}. The obstruction is not universal: the replacement channel $\mathcal E(\omega)=\Tr(\omega)P$ gives $N(\sigma)=\gamma$. Nor does the theorem exclude finite-error approximations or protocols with an unbounded random copy count. Case (c) is the generic situation in finite-dimensional systems such as multi-qubit registers, where the state dependence is in general supplied approximately, by estimation from independent copies or coherently~\cite{LloydMohseniRebentrost2014,GilyenLloydMarvianQuekWilde2022} (Appendix~\ref{sec:copies}).

By contrast, Gaussian states provide a setting in which the neuron is exactly solvable: both the activation and its estimation-based implementation can be made explicit. We now turn to this realization, keeping the quantum output as the elementary object of the network.

\textit{Theorem 2 (Gaussian closed form).---} Let $\gamma>0$ and $\sigma>0$ be zero-mean Gaussian states of $m_A$ and $m_B$ modes with Wigner covariances $V_\gamma$ and $V$, and let $\mathcal E$ be a zero-displacement Gaussian channel with matrices $(X,Y)$, so that the prediction $P>0$ has covariance $V_P=XV_\gamma X^{\!\top}+Y$; for a Gaussian state, $\rho>0$ means that all symplectic eigenvalues of its covariance exceed $1/2$. Then $N(\sigma)$ is Gaussian, with covariance $V_N=X_RS_\sigma VS_\sigma^{\!\top}X_R^{\!\top}+Y_R$. Here $S_\sigma\in Sp(2m_B,\mathbb R)$ represents $U_\sigma$ on quadratures, and $X_R$ ($2m_A\times2m_B$) and $Y_R$ define the Gaussian Petz channel of $(\gamma,\mathcal E)$~\cite{LamiDasWilde2018}; all three follow from $V_\gamma$, $V$, $X$, and $Y$ by products, inverses, and principal square roots (Appendix~\ref{sec:thm2}). In particular, for $\mathcal E=\mathrm{id}$, $X_R=I$ and $Y_R=0$, and
\begin{equation}
  N(\sigma)=U_\sigma\sigma U_\sigma^\dagger,\qquad
  V\longmapsto V_N=S_\sigma V S_\sigma^{\!\top}.
  \label{eq:gaussian-neuron}
\end{equation}
At $\sigma=P$, $S_P=I$ and $V_N=V_\gamma$: evidence that agrees with the prediction returns the prior. Pure states are reached only as limits, since substituting them makes some inverses singular.

The mechanism is a homomorphism from Gaussian operators to complex symplectic matrices~\cite{Weedbrook2012,Serafini2017,DerezinskiKarczmarczyk2017}. Write a Gaussian state as $\rho\propto\exp(-\tfrac12\hat{\mathbf r}^{\!\top}\!A_\rho\hat{\mathbf r})$, where $\hat{\mathbf r}=(\hat x_1,\hat p_1,\ldots)$ are the quadratures, with vacuum covariance $I/2$, and the real symmetric Gibbs matrix $A_\rho$ makes $\rho$ the Gibbs state of the quadratic Hamiltonian $\tfrac12\hat{\mathbf r}^{\!\top}\!A_\rho\hat{\mathbf r}$. With the symplectic form $\Omega:=\bigoplus_j\bigl(\begin{smallmatrix}0&1\\-1&0\end{smallmatrix}\bigr)$, the representation is $\Phi_\rho=\exp(-i\Omega A_\rho)$. Products, square roots, and inverses of Gaussian operators become the corresponding operations on $\Phi$, and $\Phi_\rho$ follows from the covariance by a Cayley transform, $\Phi_\rho=(W-I)(W+I)^{-1}$ with $W:=2iV_\rho\Omega$. The polar factor in Eq.~\eqref{eq:neuron}, $U_\sigma=H_\sigma^{-1}P^{1/2}\sigma^{1/2}$ with $H_\sigma:=(P^{1/2}\sigma P^{1/2})^{1/2}$, then becomes the real symplectic matrix
\begin{equation}
  S_\sigma=\Phi_S^{-1}\Phi_P^{1/2}\Phi_\sigma^{1/2},\qquad
  \Phi_S:=\bigl(\Phi_P^{1/2}\Phi_\sigma\Phi_P^{1/2}\bigr)^{1/2},
  \label{eq:symplectic-gate}
\end{equation}
where $\Phi_S$ represents $H_\sigma$. The derivation is given in Appendix~\ref{sec:thm2}. The density-operator square roots that make Eq.~\eqref{eq:neuron} intractable for generic many-qubit states are thus replaced by covariance geometry. Physically, $S_\sigma$ is a squeezer with rotation whose parameters are set by the input covariance, and Eq.~\eqref{eq:gaussian-neuron} is a state-to-state map that conserves the purity ${\Tr\rho^2=\prod_j(2\nu_j)^{-1}}$, where $\nu_j\ge\tfrac12$ are the symplectic eigenvalues of $V$; for one mode $\nu=\sqrt{\det V}=\bar n+\tfrac12$, with $\bar n$ the thermal occupation, which thus labels the purity. The neuron changes the squeezing shape without changing this spectrum.

\begin{figure*}[tp]
  \centering
  \includegraphics[width=0.98\textwidth]{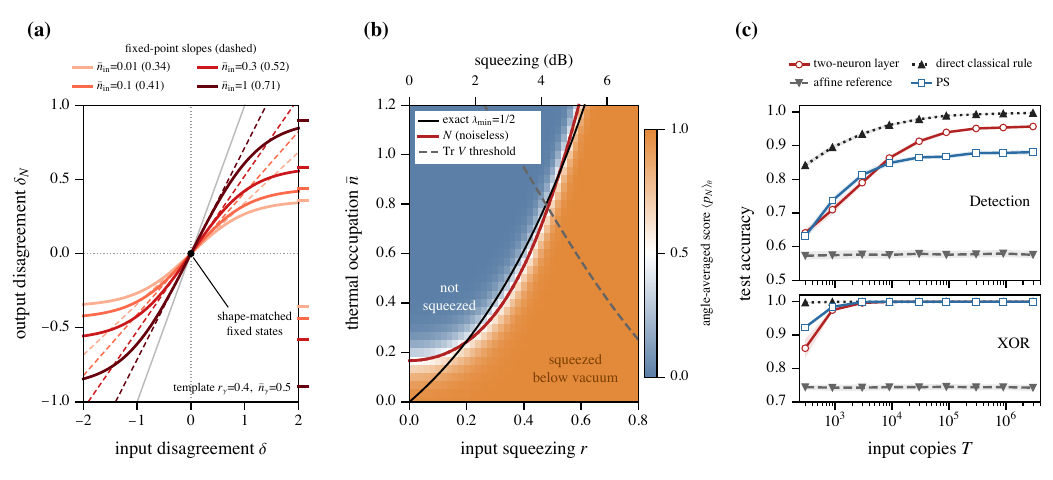}
    \caption{Gaussian activation and classification. (a) Activation law, Eq.~\eqref{eq:activation}, for the template shown and four input occupations; dashed lines have slope $q$ (in parentheses), the gray line is $\delta_N=\delta$, and ticks on the right edge mark the saturation levels. (b) Squeezing detection with exact covariances. The $1/2$ contour of an illustrative two-neuron layer, $N$ (noiseless), follows the exact boundary except near $r=0$, which it meets at $\bar n\simeq0.17$, so nearly empty thermal states are classified as squeezed; the most accurate threshold on $\Tr V$, at $3.87$, crosses that boundary. Color: logistic output averaged over the axis orientation $\theta$. The top axis gives $r$ in dB, $20r/\ln10$, which is not the noise reduction below vacuum when $\bar n>0$. (c) Test accuracy versus the copies $T$ used per decision, including control copies and rejected attempts, for both tasks. Points: means over ten trained seeds with 2000 test states each; shading: pointwise 95\% intervals. In XOR the affine reference stays near $3/4$, the largest fraction of the four cluster centers that an affine readout of $V$ can classify correctly (Appendix~\ref{sec:readouts}).}
  \label{fig:gaussian}
\end{figure*}

For one mode with $\mathcal E=\mathrm{id}$, aligned with the template $P=\gamma$, let $r_\sigma$, $r_P$, and $r_N$ be the signed squeezings of input, template, and output along the template axis, and let $\delta:=r_\sigma-r_P$ and $\delta_N:=r_N-r_P$; $\delta$ is the squeezing by which the input noise ellipse departs from the template's shape. For given $\nu_\sigma,\nu_P>\tfrac12$, one finds (Appendix~\ref{sec:aligned})
\begin{equation}
  \tanh\delta_N=q\tanh\delta,\qquad
  q:=\frac{4\nu_P\nu_\sigma-1}{4\nu_P\nu_\sigma+1}<1.
  \label{eq:activation}
\end{equation}
It is linear with slope $q$ near $\delta=0$ and saturates, $|\delta_N|<\operatorname{artanh}q=\tfrac12\ln(4\nu_P\nu_\sigma)$ for all $\delta$ [Fig.~\ref{fig:gaussian}(a)], so $q$ sets how strongly the squeezing disagreement is reduced. Since $|\delta_N|\le q|\delta|$, repeated application converges to $V_\infty=(\nu_\sigma/\nu_P)V_P$: the output acquires the template's shape while retaining the input purity. The template thus controls the limiting squeezing geometry, while the input and template temperatures determine the response through $q$. Increasing the template temperature brings $q$ closer to one and weakens this contraction.

To identify the effect of the activation, we keep the final readout affine in homodyne second moments; its real-valued decision function is evaluated before any threshold or logistic transform. Richer readouts, such as fourth moments, are already non-affine in $V$ without any neuron: they would change the readout, not the activation. The following proposition shows why fixed Gaussian layers cannot themselves supply nonlinear covariance features to this readout.

\textit{Proposition 3 (fixed Gaussian networks).---} Consider a network of any depth built from input-independent Gaussian channels and ancillas, possibly with homodyne measurements whose outcomes enter only through fixed linear displacement feedforward, without postselection or adaptive gates. On centered Gaussian inputs, any affine readout of its exact homodyne second moments has a decision function affine in the input covariance, $g(V)=b+\Tr(LV)$.

The proof rests on three facts: Gaussian channels compose into the form $V\mapsto XVX^{\!\top}+Y$, a homodyne record fed forward with a fixed gain leaves the averaged output in the same form~\cite{Weedbrook2012}, and homodyne second moments are affine in the output covariance. However deep, a fixed Gaussian network therefore changes only the coefficients $b$ and $L$. By contrast, the state-dependent gate makes $b+\Tr[LN(V)]$ non-affine. For one mode with $\mathcal E=\mathrm{id}$ and a thermal template, $V_P=\nu_P I$, every input is aligned with the template, and Eq.~\eqref{eq:activation} becomes $\tanh r_N=q\tanh r_\sigma$ at fixed $\nu_\sigma$; already $\Tr V_N=2\nu_\sigma\cosh2r_N$ is not affine in $V$. This is precisely the ingredient that Proposition~3 excludes: in the neuron's realization, the homodyne record of the control copies sets the gate. The output covariance already carries the nonlinear features, so the final readout can remain affine.

The same family also recovers affine processing, because the weakening of the activation with the template temperature is precisely controlled: for any number of modes $S_\sigma=I+O(\nu_P^{-1})$ as $\nu_P\to\infty$, uniformly on compact sets of inputs $\sigma>0$; the one-mode rate is given in Appendix~\ref{sec:hot}. An uninformative template thus leaves the input almost unchanged, and every affine decision function is the uniform limit of one-neuron functions: QBayes extends the affine model and retains it as a limiting case.

\textit{Application: Gaussian activation from Gaussian resources.---} Unlike in the CV networks of Ref.~\cite{ArrazolaSchuldKilloranQuesadaLloydBromley2019}, the activation requires no non-Gaussian gate: it comes from selecting a Gaussian gate using an estimated input covariance. For $\mathcal E=\mathrm{id}$, homodyne measurements on independent control copies provide a physical covariance estimate $\hat V$. Equation~\eqref{eq:symplectic-gate} then specifies the gate applied to the processed copies, whose conditional output covariance is $S_{\hat V}VS_{\hat V}^{\!\top}$. This approximates the ideal activation at a precision set by the number of control copies. Conditional on $\hat V$, each processed copy undergoes a Gaussian unitary, which preserves its correlations with other systems up to a local unitary. The processed copies thus remain quantum outputs available for further processing, with no success postselection.

We test this activation by asking whether an unknown Gaussian optical state is squeezed below vacuum. The condition $\lambda_{\min}(V)<1/2$ means that some quadrature has less noise than a coherent state; equivalently, the state cannot be represented as a classical mixture of coherent states~\cite{Yadin2018}. Detecting this nonclassicality when both the squeezing axis and thermal noise are unknown requires combining information from several quadratures. Our test ensemble consists of centered, one-mode squeezed thermal states with $r\in[0,0.8]$, $\bar n\in[0,1.2]$, and an axis uniformly distributed on the circle (Appendix~\ref{sec:datasets}).

Figure~\ref{fig:gaussian} connects the activation to this detection task. Panel (b) places the noiseless, angle-averaged response of an illustrative two-neuron layer beside the exact physical boundary and a trace threshold. Panel (c) tests whether the nonlinear features remain useful when both control and readout have finite measurement statistics, using independently trained two-neuron models. Three homodyne settings, $0,\pi/4,\pi/2$, use $n$ input copies each for a shared controller and $m_j$ fresh processed copies each for branch $j$. The per-decision count is $T=3n+3m_1+3m_2$. The QBayes layer reads an affine sum of measured output second moments, followed by a threshold; only the control estimate is projected onto physical covariances, with symplectic eigenvalue at least $0.501$. Templates, allocation, and readout are selected on training and validation data before the independent test (Appendix~\ref{sec:datasets}).

The learned affine reference applies the same type of readout directly to input homodyne moments. To compare with another measurement-conditioned nonlinear procedure, the homodyne-postselected reference (PS) couples each input copy to a squeezed ancilla and retains the output when an ancillary homodyne outcome falls within a learned finite window. All attempted input copies count towards $T$, including rejections. A direct classical rule instead applies $\lambda_{\min}(\hat V)<1/2$ to the measured input covariance; for XOR it uses a fixed anisotropy criterion (Appendix~\ref{sec:datasets}). These comparisons distinguish nonlinear processing of the quantum state from conditioning and from nonlinear processing of a classical record.

At $T=3\times10^6$, the two-neuron layer reaches a mean detection accuracy of $95.69\%$, compared with $57.62\%$ for the learned affine reference (majority class, $54.1\%$; best trace threshold on exact moments, $58.8\%$). The separation persists with finite control and readout statistics: the state-dependent Gaussian stage supplies useful nonlinear features while the final decision function remains affine in the measured output second moments. The XOR panel shows the same separation from the affine reference for a different input geometry. PS reaches $88.08\%$ on detection at the same $T$, while the direct rule reaches $99.73\%$; the QBayes layer overtakes PS on detection at $T=9\times10^3$ (Appendix~\ref{sec:results}). The direct rule knows the labeling criterion and spends all $T$ copies on estimating $V$; the QBayes layer spends part of them on the control estimate and is restricted to an affine readout of output second moments. The direct rule is therefore expected to be more accurate in detection, as observed. The QBayes layer, in contrast, is not given the criterion: it learns it from the training data, and its output remains a quantum state. The contribution demonstrated here is a trainable state-to-state activation whose nonlinear features can be used by a simple final classifier.

\textit{Realizability.---} The closed covariance formula specifies the rotations and squeezing required by the controller, while $T$ specifies the input copies used for one decision after training and calibration. In the evaluated test runs, the largest observed controlled squeezing is $r_S=2.3799$, or $20.67$~dB (Appendix~\ref{sec:results}). Such extremes are not needed: capping the gate squeezing at 15~dB changes the mean accuracy of the frozen models by at most 0.22 percentage points for every value of $T$ in both tasks, and in detection a 10~dB cap changes it by at most 0.02 points for $T\ge3\times10^4$ (Appendix~\ref{sec:results}). The activation thus sets a concrete experimental target. For scale, squeezed-vacuum states with 15~dB of squeezing have been measured~\cite{Vahlbruch2016}, although a programmable, input-dependent squeezing gate is more demanding than a squeezed-vacuum source. The hardware requirements of the two nonlinear procedures are distinct: the neuron uses an input-dependent squeezer, whereas PS consumes a squeezed ancillary mode per attempted copy. The simulations include finite homodyne statistics with ideal gates and instrumental calibration. An experimental test would combine this control prescription with measured optical loss, detector efficiency, and actuator response.

\textit{Conclusions.---} We have derived a nonlinear quantum activation from the minimum-change principle of Bayesian inference. Training chooses the model, that is, the prior and its channel; self-consistency fixes how each incoming state is processed. The output is itself a quantum state, so the same operation can serve as a retrodictive update or as a learnable module inside a quantum network, with classification introduced only at the readout. Bayesian inference thus becomes a principle for designing the activation, rather than an interpretation added to a separately chosen gate ansatz.

For Gaussian states, this principle yields a closed covariance formula and a realization through homodyne estimation and feedforward. The state-controlled unitary converts input squeezing geometry into nonlinear output features, which an affine readout exploits in the squeezing-detection and XOR tasks. The comparison with fixed Gaussian processing locates the additional expressivity in the activation, and the hot-template limit connects it continuously to the affine model. Together, these results provide an interpretable learning element whose quantum action and measurement requirements can both be specified.

Two directions remain open. One is how far this expressive power extends: whether sufficiently wide layers with trainable Gaussian preprocessing and templates, followed by an affine readout, can uniformly approximate any continuous function of $V$ on compact sets of covariances of states $\sigma>0$, in the sense of Cybenko~\cite{Cybenko1989}. The other concerns finite-dimensional systems such as multi-qubit registers, where case (c) of Theorem~1 is generic and the state dependence is in general supplied approximately. Constructing such realizations, and quantifying how their copy cost grows with depth, would make the inference-based activation a general design principle for state-to-state learning layers.

\textit{Acknowledgements.---} G.E. and M.A.M.-D. acknowledge financial support from grant PID2025-168015NB-I00, funded by MICIU/AEI/10.13039/501100011033; project TEC-2024/COM-84 QUITEMAD-CM; the MADQuantum-CM project, funded by the Comunidad de Madrid and by the Recovery, Transformation and Resilience Plan (NextGenerationEU) of the European Union; the Quantum ENIA project of the Ministry of Economic Affairs; and the Madrid ELLIS Unit (CAM). G.E. further acknowledges support from the CAM program PIPF-2023/COM-30067.

\clearpage
\onecolumngrid
\appendix
\setcounter{secnumdepth}{3}
\renewcommand{\theproposition}{\thesection\arabic{proposition}}
\renewcommand{\thecorollary}{\thesection\arabic{corollary}}

\section{Scope and notation}\label{sec:scope}

These appendices contain the proofs of the results stated in the main text and the protocol of its numerical simulation. Appendix~\ref{sec:polar} proves Eq.~\eqref{eq:factorization} and Theorem~1 and states the access model behind the copy counts; Appendix~\ref{sec:gaussian} proves Theorem~2, the activation law of Eq.~\eqref{eq:activation}, and the hot-template limit; and Appendix~\ref{sec:photonic} proves Proposition~3 and documents the simulation of Fig.~\ref{fig:gaussian}(c) and the parameters of panels~(a) and~(b). Equations, theorems, and figures numbered without a letter prefix are those of the main text.

The starting point is the update rule of Bai, Buscemi, and Scarani (BBS)~\cite{BaiBuscemiScarani2024}. From that work we take the reverse channel $R_\tau$ defined by a prior $\gamma$, a forward channel $\mathcal E$, and a reference state $\tau$; the fact that $R_\tau$ is the Petz map when the reference commutes with the prediction $P:=\mathcal E(\gamma)$; and the case in which $R_\tau$ is applied to the reference itself, which BBS note and leave open. To these we add three results. First, for every reference the BBS operator factorizes as $D_\tau=P^{-1/2}U_\tau$, where $U_\tau$ is the Uhlmann unitary of the pair $(P,\tau)$, so that $R_\tau$ is the Petz map preceded by a unitary gate, Eq.~\eqref{eq:factorization}. Second, a fixed reference can be absorbed into the channel and is therefore redundant in a trainable family of channels (Appendix~\ref{sec:fixed}). Third, with the reference set equal to the evidence, $N(\sigma):=R_\sigma(\sigma)$ is a neuron: the prior $\gamma$ is its trainable template, $\mathcal E$ its trainable channel, the evidence $\sigma$ its input, and the state-controlled gate $U_\sigma$ its activation; Theorems~1 and~2 and Proposition~3 establish where it is linear, what it costs in copies, and its closed form on Gaussian states.

In Appendix~\ref{sec:polar} the Hilbert spaces are finite-dimensional, the prior $\gamma>0$ is a density operator on $\mathcal H_A$, and the channel $\mathcal E:\mathcal B(\mathcal H_A)\to\mathcal B(\mathcal H_B)$ is completely positive and trace preserving (CPTP). The prediction is assumed to be full rank, $P>0$. This is a hypothesis, not a consequence of complete positivity: the CPTP map $\mathcal E(\omega)=\Tr(\omega)\,|0\rangle\langle0|$ gives a rank-one $P$ for every $\gamma$. For $\mathcal E=\id$, $P=\gamma$. The evidence $\sigma$ and the reference $\tau$ are density operators on $\mathcal H_B$, full rank unless stated otherwise. For invertible $X$, $\pol(X):=X|X|^{-1}$ with $|X|:=(X^\dagger X)^{1/2}$; the same unitary gives the left decomposition $X=(XX^\dagger)^{1/2}\pol(X)$, because $\pol(X)\,|X|\,\pol(X)^\dagger=(XX^\dagger)^{1/2}$. We write $X_\sigma:=P^{1/2}\sigma^{1/2}$, $U_\sigma:=\pol(X_\sigma)$, and $H_\sigma:=(X_\sigma X_\sigma^\dagger)^{1/2}=(P^{1/2}\sigma P^{1/2})^{1/2}$, so that $X_\sigma=U_\sigma|X_\sigma|=H_\sigma U_\sigma$; $X_\tau$ and $U_\tau$ are defined likewise.

For $m$ bosonic modes, $\hat{\mathbf r}:=(\hat x_1,\hat p_1,\dots,\hat x_m,\hat p_m)^{\top}$, $[\hat r_j,\hat r_k]=i\Omega_{jk}$, and $\Omega:=\bigoplus_{j=1}^{m}\bigl(\begin{smallmatrix}0&1\\-1&0\end{smallmatrix}\bigr)$. The Wigner covariance of a state $\rho$ is $V_{jk}:=\langle\{\hat r_j-\bar r_j,\hat r_k-\bar r_k\}\rangle/2$, with $\langle\cdot\rangle:=\Tr(\rho\,\cdot)$, $\bar r_j:=\langle\hat r_j\rangle$, and the anticommutator $\{A,B\}:=AB+BA$, so that the vacuum has $V=I/2$ and physicality reads $V+i\Omega/2\ge0$. In one mode, $\nu=\sqrt{\det V}=\bar n+\frac12$ is the symplectic eigenvalue, and a Gaussian $\rho$ has $\Tr\rho^2=1/(2\nu)$. A Gaussian state is full rank if and only if all its symplectic eigenvalues exceed $\frac12$; the Gaussian calculus of Appendix~\ref{sec:gaussian} is stated for such states, and pure states are reached only as limits.

\section{Polar factorization and operational scope}\label{sec:polar}

\subsection{Factorization of the BBS rule}\label{sec:fixed}

This subsection proves Eq.~\eqref{eq:factorization} and draws three consequences from it: the unitary in Eq.~\eqref{eq:factorization} is the Uhlmann unitary of the prediction and the reference, a fixed reference can be absorbed into the channel, and the neuron has a form free of the polar factor, from which Theorem~1 follows in Appendix~\ref{sec:exact}.

For a reference $\tau>0$, the BBS reverse channel is
\begin{equation}
  R_\tau(\omega):=\gamma^{1/2}\mathcal E^\dagger(D_\tau\omega D_\tau^\dagger)\gamma^{1/2},\qquad
  D_\tau:=\tau^{1/2}(\tau^{1/2}P\tau^{1/2})^{-1/2}.
  \label{eq:S-BBS}
\end{equation}
BBS obtain it from a minimum-change principle and prove that its minimizer is unique for a strictly positive forward process operator and $\tau>0$~\cite{BaiBuscemiScarani2024}. The algebra below needs only $\gamma,P,\tau>0$; it does not extend that uniqueness to rank-deficient process operators, such as those of unitary channels, including $\mathcal E=\id$.

Equation~\eqref{eq:factorization} follows directly: with $|X_\tau|=(\tau^{1/2}P\tau^{1/2})^{1/2}$, one has
\begin{equation}
  P^{-1/2}U_\tau=P^{-1/2}X_\tau|X_\tau|^{-1}=\tau^{1/2}|X_\tau|^{-1}=D_\tau,
  \label{eq:S-factor}
\end{equation}
and therefore $R_\tau(\omega)=\mathrm{Petz}_{\gamma,\mathcal E}(U_\tau\omega U_\tau^\dagger)$, with $\mathrm{Petz}_{\gamma,\mathcal E}(\omega):=\gamma^{1/2}\mathcal E^\dagger(P^{-1/2}\omega P^{-1/2})\gamma^{1/2}$. The second factor is a channel: it is completely positive by composition, and $\Tr\,\mathrm{Petz}_{\gamma,\mathcal E}(\omega)=\Tr(P\,P^{-1/2}\omega P^{-1/2})=\Tr\omega$. For $\mathcal E=\id$ it is the identity.

The reference enters only through the unitary factor. More generally, $\Tr[\gamma^{1/2}\mathcal E^\dagger(D\omega D^\dagger)\gamma^{1/2}]=\Tr(D^\dagger PD\,\omega)$, so a map of this form is trace preserving if and only if $D=P^{-1/2}W$ with $W$ unitary. Within this family the reference only selects $W$, and the BBS operator $D_\tau$ corresponds to $W=U_\tau$, which maximizes $|\Tr(W^\dagger X_\tau)|$: if $X_\tau=L\Sigma R^\dagger$ is a singular-value decomposition, then $|\Tr(W^\dagger X_\tau)|\le\Tr\Sigma=\Tr|X_\tau|$, with equality at $W=LR^\dagger=U_\tau$, and $(\Tr|X_\tau|)^2$ is the fidelity of $P$ and $\tau$~\cite{Uhlmann1976}; in this sense $U_\tau$ is the Uhlmann unitary of the pair $(P,\tau)$. Moreover, $U_\tau=I$ if and only if $[\tau,P]=0$: commuting positive square roots have a positive product, and conversely $U_\tau=I$ makes $P^{1/2}\tau^{1/2}$ self-adjoint, so that $P^{1/2}$ and $\tau^{1/2}$, and hence $P$ and $\tau$, commute.

A fixed reference can be absorbed into the channel. Let $\mathcal E_\tau(\omega):=U_\tau^\dagger\mathcal E(\omega)U_\tau$. Then $\mathcal E_\tau(\gamma)^{-1/2}=U_\tau^\dagger P^{-1/2}U_\tau$ and $\mathcal E_\tau^\dagger(Y)=\mathcal E^\dagger(U_\tau YU_\tau^\dagger)$, so that $\mathrm{Petz}_{\gamma,\mathcal E_\tau}=R_\tau$ by Eq.~\eqref{eq:factorization}. Such a reference is therefore redundant in any trainable family of channels closed under composition with unitaries.

The proofs below use a form of the neuron without the polar factor. Since $\sigma=X_\sigma^\dagger P^{-1}X_\sigma$ and $X_\sigma U_\sigma^\dagger=H_\sigma$,
\begin{equation}
  U_\sigma\sigma U_\sigma^\dagger=H_\sigma P^{-1}H_\sigma=P^{1/2}\bigl(P^{-1}\#\sigma\bigr)^2P^{1/2},
  \label{eq:S-leftpolar}
\end{equation}
where $A\#B:=A^{1/2}(A^{-1/2}BA^{-1/2})^{1/2}A^{1/2}$ is the matrix geometric mean~\cite{KuboAndo1980}, so that $P^{-1}\#\sigma=P^{-1/2}H_\sigma P^{-1/2}$. Equation~\eqref{eq:neuron} then reads
\begin{equation}
  N(\sigma)=\gamma^{1/2}\mathcal E^\dagger\!\left[\bigl(P^{-1}\#\sigma\bigr)^2\right]\gamma^{1/2}.
  \label{eq:S-gmean}
\end{equation}
For singular $\sigma$ the polar factor is fixed only on $\operatorname{supp}\sigma$ and must be completed to a unitary; Eq.~\eqref{eq:S-leftpolar} holds for every completion, and its right-hand side, like Eq.~\eqref{eq:S-gmean}, involves none, so $N(\sigma)$ does not depend on the completion. Equations~\eqref{eq:S-leftpolar} and~\eqref{eq:S-gmean} are the forms used in the proof of Theorem~1 (Appendix~\ref{sec:exact}).

BBS also consider applying $R_\tau$ to the reference itself, which yields their quantum counterpart of Jeffrey's update; they note that the result depends nonlinearly on $\tau$ and leave this dependence open~\cite{BaiBuscemiScarani2024}. In the axiomatic framework of Parzygnat and Buscemi, each fixed prior--channel pair is assigned a linear CPTP reverse map~\cite{ParzygnatBuscemi2023}. The self-consistent rule $N(\sigma)=R_\sigma(\sigma)$ is not one such map: it selects a channel using the state being processed, and therefore lies outside that linear-map requirement without contradicting it. Its nonlinearity is carried entirely by the gate $U_\sigma$, and its physical realization requires an access model (Appendix~\ref{sec:copies}).

\subsection{Proof of Theorem~1}\label{sec:exact}

Cases~(a) and~(b) evaluate the geometric mean in Eq.~\eqref{eq:S-gmean}, and case~(c) evaluates Eq.~\eqref{eq:S-leftpolar} on a segment of qubit states. Case~(a) is immediate. If $[\sigma,P]=0$, then $H_\sigma=P^{1/2}\sigma^{1/2}$ and $P^{-1}\#\sigma=P^{-1/2}\sigma^{1/2}$. Hence $(P^{-1}\#\sigma)^2=P^{-1/2}\sigma P^{-1/2}$, and Eq.~\eqref{eq:S-gmean} gives $N(\sigma)=\mathrm{Petz}_{\gamma,\mathcal E}(\sigma)$: on the convex set of states that commute with $P$, the neuron is a fixed channel and hence linear.

For case~(b), let $\sigma=|\psi\rangle\langle\psi|$. Here $P^{1/2}$ is the positive square root of the density operator $P=\mathcal E(\gamma)$, not a channel or a unitary, so $|\phi\rangle:=P^{1/2}|\psi\rangle$ is an unnormalized vector with $\langle\phi|\phi\rangle=\langle\psi|P|\psi\rangle=:p_\psi>0$. The square root of $P^{1/2}\sigma P^{1/2}=|\phi\rangle\langle\phi|$ is $|\phi\rangle\langle\phi|/\sqrt{p_\psi}$, hence $P^{-1}\#\sigma=\sigma/\sqrt{p_\psi}$ and $(P^{-1}\#\sigma)^2=\sigma/p_\psi$, and Eq.~\eqref{eq:S-gmean} gives
\begin{equation}
  N(\sigma)=\frac{M(\sigma)}{p_\psi},\qquad M(\omega):=\gamma^{1/2}\mathcal E^\dagger(\omega)\gamma^{1/2}.
  \label{eq:S-pure}
\end{equation}
The map $M$ is completely positive by composition, and trace nonincreasing because $\Tr M(\omega)=\Tr(P\omega)$ and $P\le I_B$. It is therefore the success branch of an instrument that acts on a single copy, completed by the failure branch $\omega\mapsto\Tr[(I_B-P)\omega]\,\xi_A$ for any fixed state $\xi_A$. On input $\sigma$ the instrument succeeds with probability $\Tr M(\sigma)=p_\psi$ and then outputs exactly $M(\sigma)/p_\psi=N(\sigma)$; repeating it on fresh copies until success consumes $1/p_\psi$ copies on average. The construction relies on the promise of purity: on mixed $\sigma$ its success output $M(\sigma)/\Tr(P\sigma)$ generally differs from $N(\sigma)$.

The proof of case~(c), for mixed evidence, has two steps: a Bloch coordinate of $N$ is not rational along an affine segment of mixed states, whereas every protocol with a bounded number of copies has outputs rational along that segment.\label{sec:finite} Take $\mathcal E=\id$, $P=\gamma=\diag(a,1-a)$ with $0<a<1$ and $a\neq\frac12$, and
\begin{equation}
  \sigma(t):=(1-t)|0\rangle\langle0|+t|+\rangle\langle+|=\begin{pmatrix}1-t/2&t/2\\ t/2&t/2\end{pmatrix},\qquad 0<t<1.
  \label{eq:S-segment}
\end{equation}
Since $\det\sigma(t)=t(1-t)/2>0$, every state on this open segment is mixed and full rank, and none commutes with $P$. For a $2\times2$ matrix $Y$ with positive eigenvalues, the Cayley--Hamilton theorem gives
\begin{equation}
  Y^{1/2}=\frac{Y+\sqrt{\det Y}\,I}{\sqrt{\Tr Y+2\sqrt{\det Y}}}.
  \label{eq:S-CH}
\end{equation}
For $Y=P^{1/2}\sigma(t)P^{1/2}$, one has $\Tr Y=h$ and $\sqrt{\det Y}=\mu f$, with $h:=a+t(1-2a)/2$, $\mu:=\sqrt{a(1-a)}$, and $f:=\sqrt{t(1-t)/2}$. Since $\mathrm{Petz}_{\gamma,\id}=\id$ and $H_\sigma=Y^{1/2}$, Eq.~\eqref{eq:S-leftpolar} gives
\begin{equation}
  N(\sigma(t))=\frac{(Y+\mu fI)\,P^{-1}\,(Y+\mu fI)}{h+2\mu f}.
  \label{eq:S-Nt}
\end{equation}
With $(YP^{-1}Y)_{01}=\mu t/2$, $(P^{-1}Y+YP^{-1})_{01}=t/(2\mu)$, and $(P^{-1})_{01}=0$,
\begin{equation}
  x(t):=2\,\mathrm{Re}\,\langle0|N(\sigma(t))|1\rangle=\frac{t\,(f+\mu)}{h+2\mu f}.
  \label{eq:S-xt}
\end{equation}

Suppose that $x=g$ on an open subinterval for a rational function $g$. Clearing denominators gives $f\,(t-2\mu g)=gh-t\mu$. If $t-2\mu g$ is not identically zero, then $f=(gh-t\mu)/(t-2\mu g)$ there, and $f^2=t(1-t)/2$ would be the square of a rational function; this is impossible, because its zero at $t=0$ is simple, whereas every zero or pole of a rational square has even multiplicity. If $t-2\mu g\equiv0$, then $g=t/(2\mu)$, and the right-hand side becomes $t(h-2\mu^2)/(2\mu)=t(2a-1)(a-t/2)/(2\mu)$, which is not identically zero for $a\neq\frac12$. Both steps extend from the subinterval because an identity between rational functions on an interval holds identically. Hence $x(t)$ is not rational on any open subinterval.

Any fixed protocol, deterministic or postselected, that uses at most $k<\infty$ copies can be padded with unused copies and represented by an instrument acting linearly on $\sigma(t)^{\otimes k}$, with fixed ancillas, classical randomness, and conditional operations included in that instrument. Its unnormalized output entries are polynomials of degree at most $k$ in $t$. Conditioning on a fixed success event divides them by the success probability, another such polynomial, so every output coordinate is rational in $t$ wherever that probability is nonzero. By Eq.~\eqref{eq:S-xt}, no such protocol implements $N$ exactly on any open subinterval of the segment.

The obstruction depends on the channel. For the replacement channel $\mathcal E(\omega)=\Tr(\omega)P$, $\mathcal E^\dagger(Y)=\Tr(PY)I_A$, so $\mathrm{Petz}_{\gamma,\mathcal E}(\omega)=\gamma\Tr\omega$ and $N(\sigma)=\gamma$ for every $\sigma$, which is implemented by preparing $\gamma$.

\subsection{Realization from copies}\label{sec:copies}

The copy counts of the main text rest on an access model. The evidence is supplied by a stationary source that emits independent copies of the same unknown state $\sigma$. The per-decision count $T$ includes every emitted copy, whether it is measured to form the control record, processed by a gate, or discarded after a failed herald. The control record is classical and reusable: once the gate is set, it can process any number of later copies, whereas each branch of a layer acts on a copy of its own. No quantum memory is needed; the requirement is stationarity during the acquisition, since a drift of the source between control and processed copies yields the gate of a different state. In a layered network, if layer $\ell$ uses $n_\ell$ control copies of its input and has $k_\ell$ branches, and $T_\ell$ of its joint outputs are required, then
\begin{equation}
  T_{\ell-1}=n_\ell+k_\ell T_\ell,\qquad T_0=T.
  \label{eq:S-recursion}
\end{equation}
Control copies enter additively, weighted by the widths of the preceding layers, and only the branches multiply. If the branches of the last layer $L$ are read out separately, with $T_{L,j}$ outputs of branch $j$, the product $k_LT_L$ is replaced by $\sum_jT_{L,j}$. The recursion is an accounting of copies; the accuracy reached with them is evaluated in Appendix~\ref{sec:photonic}. All results of the main text use one layer with three homodyne settings, for which $n_1=3n$, branch $j$ is read out with $T_{1,j}=3m_j$ copies, and $T=3n+3m_1+3m_2$.

The main text realizes the gate with an estimated control. Let $d$ be the record of the control copies and $\hat\sigma_d>0$ its estimate; in the Gaussian simulations, $\hat\sigma_d$ is fixed by the covariance $\hat V$ obtained by homodyne estimation, whose sampling law is given in Appendix~\ref{sec:datasets}. Conditioned on $d$, each processed copy undergoes the fixed channel
\begin{equation}
  \mathcal C_d(\omega):=\mathrm{Petz}_{\gamma,\mathcal E}\bigl(U_{\hat\sigma_d}\,\omega\,U_{\hat\sigma_d}^\dagger\bigr).
  \label{eq:S-Phid}
\end{equation}
The nonlinear dependence on $\sigma$ thus enters through the classical computation of the gate from the control record; the processed copy is never measured, and it is delivered as a quantum state. Since $\sigma\mapsto U_\sigma$ is continuous on full-rank states, $\mathcal C_d(\sigma)\to N(\sigma)$ as $\hat\sigma_d\to\sigma$. If the processed copy is correlated with another system $R$, its conditional output is $(\mathcal C_d\otimes\id_R)(\varrho_{BR})$; for $\mathcal E=\id$, $\mathcal C_d$ is unitary and preserves both the spectrum of the copy and its correlations with $R$. These statements hold conditionally on the record: averaging over records mixes unitaries, and preparing a state from $\hat\sigma_d$ would replace the copy instead of processing it.

The estimated controller is not the only conceivable realization. For finite-dimensional registers, coherent routes avoid learning $\sigma$: density-matrix exponentiation simulates $e^{-i\sigma\theta}$ from fresh copies~\cite{LloydMohseniRebentrost2014}, quantum singular value transformation~\cite{GilyenSuLowWiebe2019} of the resulting block encodings gives the polar factor of $X_\sigma$~\cite{LloydEtAl2020,QuekRebentrost2022}, and the Petz step has its own coherent algorithm~\cite{GilyenLloydMarvianQuekWilde2022}. Their copy counts grow as inverse powers of the smallest singular value of $X_\sigma$ and of the tolerated error~\cite{UtsumiNakataWangTakagi2025}, and constructing $U_\sigma$ is an instance of the Uhlmann transformation problem~\cite{BostanciEtAl2026}. In the Gaussian sector the partial swap that drives density-matrix exponentiation is not a Gaussian operation: its generator, the swap of two modes, is the parity of their antisymmetric combination, which is not quadratic in the mode operators. We do not analyze these routes here; every result reported in the main text uses the estimated controller.

\section{Gaussian sector}
\label{sec:gaussian}

\subsection{Proof of Theorem~2}\label{sec:thm2}

Theorem~2 rests on three facts, proved in turn: centered Gaussian operators are represented by complex symplectic matrices computed from the covariance; in this representation the polar factor $U_\sigma$ is the Gaussian unitary with the real symplectic matrix $S_\sigma$ of Eq.~\eqref{eq:symplectic-gate}; and the Petz step of a Gaussian channel is a Gaussian channel.

First, a bounded centered Gaussian operator $O$ acts on the quadratures through a complex matrix $\Phi_O$, defined by
\begin{equation}
  \hat{\mathbf r}\,O=O\,\Phi_O\hat{\mathbf r}
  \label{eq:S-rep}
\end{equation}
on a dense domain; for invertible $O$ this reads $O^{-1}\hat{\mathbf r}O=\Phi_O\hat{\mathbf r}$. The map is multiplicative, $\Phi_{O_1O_2}=\Phi_{O_1}\Phi_{O_2}$, and determines $O$ up to a nonzero scalar~\cite{DerezinskiKarczmarczyk2017}; a Gaussian unitary $G$ with $G^\dagger\hat{\mathbf r}G=S\hat{\mathbf r}$ has $\Phi_G=S$. For a full-rank state $\rho\propto e^{-Q(A_\rho)}$, with $Q(A):=\hat{\mathbf r}^{\top}A\hat{\mathbf r}/2$, the commutator $[Q(A),\hat{\mathbf r}]=-i\Omega A\hat{\mathbf r}$ gives $\Phi_\rho=e^{-i\Omega A_\rho}$. The eigenvalues of $\Phi_\rho$ are $e^{\pm\beta_j}>0$, so the principal root $\Phi_\rho^{1/2}=e^{-i\Omega A_\rho/2}$ represents $\rho^{1/2}$, and $\Phi_\rho$ is symplectic because $\Omega A_\rho$ is a Hamiltonian matrix.

The matrix $\Phi_\rho$ follows from the covariance. In one mode with $V=\nu I$ one has $A=\beta I$ with $\nu=\frac12\coth(\beta/2)$. Since $(i\Omega)^2=I$, $e^{-i\beta\Omega}=\cosh\beta\,I-\sinh\beta\,i\Omega=[(4\nu^2+1)I-4\nu\,i\Omega]/(4\nu^2-1)=(W-I)(W+I)^{-1}$ with $W:=2i\nu\Omega$. For several modes, a symplectic Williamson matrix $F_\rho$ with $V_\rho=F_\rho(\bigoplus_j\nu_jI_2)F_\rho^{\top}$ gives $A_\rho=F_\rho^{-\top}(\bigoplus_j\beta_jI_2)F_\rho^{-1}$, so both $\Phi_\rho$ and $2iV_\rho\Omega$ are conjugated by $F_\rho$ from their thermal values. Hence
\begin{equation}
  \Phi_\rho=e^{-i\Omega A_\rho}=(W_\rho-I)(W_\rho+I)^{-1},\qquad W_\rho:=2iV_\rho\Omega,
  \label{eq:cayley}
\end{equation}
which is the Cayley transform quoted in the main text. It requires $\nu_j>\frac12$: at $\nu_j=\frac12$ the matrix $W_\rho+I$ is singular, which is the pure boundary excluded by $\rho>0$.

Second, the polar factor is a Gaussian unitary. As shown above, $\Phi_P^{1/2}$ and $\Phi_\sigma^{1/2}$ represent $P^{1/2}$ and $\sigma^{1/2}$. By multiplicativity, $P^{1/2}\sigma P^{1/2}$ has matrix $\Phi_P^{1/2}\Phi_\sigma\Phi_P^{1/2}$. Since this operator is, up to normalization, a full-rank Gaussian state, its positive root $H_\sigma$ is represented by $\Phi_S:=(\Phi_P^{1/2}\Phi_\sigma\Phi_P^{1/2})^{1/2}$; as in the main text, $\Phi_S$ is the matrix of $H_\sigma$, not of $S_\sigma$. Each of $\Phi_P^{1/2}$, $\Phi_\sigma^{1/2}$, and $\Phi_S$ has the form $e^{-i\Omega A}$ with $A$ real, so complex conjugation inverts it. For $S_\sigma:=\Phi_S^{-1}\Phi_P^{1/2}\Phi_\sigma^{1/2}$ this gives
\begin{equation}
  \overline{S_\sigma}=\Phi_S\,\Phi_P^{-1/2}\Phi_\sigma^{-1/2}
  =\Phi_S^{-1}\bigl(\Phi_P^{1/2}\Phi_\sigma\Phi_P^{1/2}\bigr)\Phi_P^{-1/2}\Phi_\sigma^{-1/2}
  =\Phi_S^{-1}\Phi_P^{1/2}\Phi_\sigma^{1/2}=S_\sigma,
  \label{eq:S-real}
\end{equation}
so the matrix is real and, as a product of symplectic matrices, symplectic. Let $G$ be a Gaussian unitary with $\Phi_G=S_\sigma$. The bounded centered Gaussian operators $X_\sigma=P^{1/2}\sigma^{1/2}$ and $H_\sigma G$ have the same matrix $\Phi_P^{1/2}\Phi_\sigma^{1/2}=\Phi_SS_\sigma$, so $X_\sigma=zH_\sigma G$ for a scalar $z$, and $X_\sigma X_\sigma^\dagger=H_\sigma^2$ gives $|z|=1$. Because $P,\sigma>0$, $X_\sigma$ is injective with dense range, so its unitary polar factor is unique and equals $zG$. Up to an irrelevant phase, $U_\sigma$ is therefore the Gaussian unitary with quadrature matrix $S_\sigma$.

Third, for a centered Gaussian channel $V\mapsto XVX^\top+Y$~\cite{Weedbrook2012}, with $V_P=XV_\gamma X^\top+Y$, the Petz map is a Gaussian channel~\cite{LamiDasWilde2018}. Converted from the doubled covariance of that reference to ours, its matrices are
\begin{equation}
  K_\rho:=\bigl[I+(2V_\rho\Omega)^{-2}\bigr]^{1/2}V_\rho,\qquad
  X_R:=K_\gamma X^\top K_P^{-1},\qquad
  Y_R:=V_\gamma-X_RV_PX_R^\top,
  \label{eq:gaussian-petz}
\end{equation}
with the principal root. In a Williamson frame, $K_\rho=F_\rho[\bigoplus_j(\nu_j^2-\frac14)^{1/2}I_2]F_\rho^\top$, which is real, symmetric, and positive for $\rho>0$. No inverse of $X$ occurs, so singular $X$ is allowed as long as $P>0$.

Combining the three facts, the neuron applies the Petz step to the physical state $U_\sigma\sigma U_\sigma^\dagger$, so
\begin{equation}
  \widetilde V:=S_\sigma VS_\sigma^\top,\qquad V_N=X_R\widetilde VX_R^\top+Y_R .
  \label{eq:Gaussian-output}
\end{equation}
Every matrix involved follows from $V_\gamma$, $V$, $X$, and $Y$ by products, inverses, and principal square roots, which proves Theorem~2. The proof works with the polar factor and not with Eq.~\eqref{eq:S-gmean} because the operator $(P^{-1}\#\sigma)^2$ of that equation equals $I$ at $\sigma=P$, is not trace class, and has no covariance of its own. At $\sigma=P$, $\Phi_\sigma=\Phi_P$ and $\Phi_S=\Phi_P$, so $S_P=I$ and $V_N=V_\gamma$ by the definition of $Y_R$. For $\mathcal E=\id$, $X_R=I$ and $Y_R=0$, and since $i\Omega\widetilde V=S_\sigma^{-\top}(i\Omega V)S_\sigma^{\top}$, the neuron conserves the symplectic spectrum of $V$, and hence the purity $\Tr\rho^2=\prod_j(2\nu_j)^{-1}$.

The construction is equivariant under a common change of symplectic frame. Let $F$ be real symplectic, and set $V':=FVF^\top$ and $V_P':=FV_PF^\top$. Then $W'=FWF^{-1}$, so the Cayley transforms and their principal roots are conjugated by $F$, and
\begin{equation}
  S_\sigma'=FS_\sigma F^{-1},\qquad \widetilde V'=F\widetilde VF^\top .
  \label{eq:frame}
\end{equation}
This equivariance permits a common change of frame, used in Appendix~\ref{sec:aligned}; it does not allow the two states to be diagonalized independently.

Theorem~2 and the simulations use centered states, but first moments do not enter Eq.~\eqref{eq:Gaussian-output}, for the following reason. Let $D_\xi$ be the displacement operator, with $D_\xi^\dagger\hat{\mathbf r}D_\xi=\hat{\mathbf r}+\xi$. If $O_0$ is a centered Gaussian operator with matrix $\Phi_O$, the displaced operator $O:=D_\xi O_0D_\xi^\dagger$ satisfies
\begin{equation}
  \hat{\mathbf r}\,O=O\,(\Phi_O\hat{\mathbf r}+\mathbf c_O),\qquad \mathbf c_O:=(I-\Phi_O)\,\xi,
  \label{eq:S-affine-rep}
\end{equation}
so the relation~\eqref{eq:S-rep} becomes affine, with the same linear part. For a product,
\begin{equation}
  \hat{\mathbf r}\,O_1O_2=O_1O_2\,\bigl(\Phi_{O_1}\Phi_{O_2}\hat{\mathbf r}+\Phi_{O_1}\mathbf c_{O_2}+\mathbf c_{O_1}\bigr):
  \label{eq:S-affine-product}
\end{equation}
the linear parts multiply as in the centered case, and the displacements do not enter them. The square roots of displaced states are the displaced square roots of the centered ones, and $P^{1/2}\sigma P^{1/2}$ is again proportional to a Gaussian state, in general displaced. Hence $P^{1/2}$, $\sigma^{1/2}$, and $H_\sigma$ keep the linear parts $\Phi_P^{1/2}$, $\Phi_\sigma^{1/2}$, and $\Phi_S$, and the argument given above for the polar factor applies to them without change: $U_\sigma^\dagger\hat{\mathbf r}\,U_\sigma=S_\sigma\hat{\mathbf r}+\mathbf c_\sigma$, with the same $S_\sigma$ and a real vector $\mathbf c_\sigma$ fixed by the means. The gate is thus the Gaussian unitary with matrix $S_\sigma$ followed by a displacement, which shifts the mean of the processed copy and leaves its covariance $S_\sigma VS_\sigma^\top$ unchanged.

The Petz step behaves in the same way. Write $\mathcal D_\xi(\omega):=D_\xi\omega D_\xi^\dagger$. A Gaussian channel with a displacement term is $\mathcal E=\mathcal D_y\circ\mathcal E_0$ with $\mathcal E_0$ centered, and a displaced prior is $\gamma=\mathcal D_a(\gamma_0)$ with $\gamma_0$ centered. Since Gaussian channels are covariant under displacements, $\mathcal E_0\circ\mathcal D_a=\mathcal D_{Xa}\circ\mathcal E_0$, the prediction is $P=\mathcal D_{y+Xa}(P_0)$ with $P_0:=\mathcal E_0(\gamma_0)$, and the definition of the Petz map gives
\begin{equation}
  \mathrm{Petz}_{\gamma,\mathcal E}=\mathcal D_a\circ\mathrm{Petz}_{\gamma_0,\mathcal E_0}\circ\mathcal D_{y+Xa}^{-1},
  \label{eq:S-petz-displaced}
\end{equation}
that is, the centered Petz map composed with displacements. The output covariance is therefore given by Eq.~\eqref{eq:Gaussian-output} for all first moments; only the output mean depends on them.

\subsection{One-mode activation}
\label{sec:aligned}

This subsection proves the activation law, Eq.~\eqref{eq:activation}, and the properties of Fig.~\ref{fig:gaussian}(a) stated in the main text. Throughout, $\mathcal E=\id$, so that $P=\gamma$, and both states are one-mode and full rank. For a common squeezing axis,
\begin{equation}
 V_P=\nu_P\diag(e^{-2r_P},e^{2r_P}),\qquad
 V=\nu_\sigma\diag(e^{-2r_\sigma},e^{2r_\sigma}),
 \label{eq:aligned-data}
\end{equation}
where the signed squeezings $r_P$ and $r_\sigma$ allow both orientations of the axes, $\delta:=r_\sigma-r_P$, and $c:=4\nu_P\nu_\sigma>1$.

\begin{proposition}[One-mode activation]
\label{prop:aligned}
For the pair~\eqref{eq:aligned-data}, the gate is $S_\sigma=\diag(e^s,e^{-s})$ with
\begin{equation}
 \tanh s=\frac{\sinh2\delta}{c+\cosh2\delta},
 \label{eq:aligned-S}
\end{equation}
so that $|s|\le|\delta|$. The output keeps $\nu_\sigma$ and has squeezing $r_N=r_\sigma-s$, and $\delta_N:=r_N-r_P$ satisfies
\begin{equation}
 e^{2\delta_N}=\frac{ce^{2\delta}+1}{c+e^{2\delta}},\qquad
 \tanh\delta_N=q\tanh\delta,\qquad q:=\frac{c-1}{c+1}\in(0,1),
 \label{eq:S-activation}
\end{equation}
which is Eq.~\eqref{eq:activation}.
\end{proposition}

\begin{proof}
The proof has three steps: a formula for the gate that holds for every one-mode pair, its evaluation in a frame in which the template is thermal, and the resulting law for the squeezing.

For one mode, $\Phi_P^{1/2}$, $\Phi_\sigma^{1/2}$, and $\Phi_S^2=\Phi_P^{1/2}\Phi_\sigma\Phi_P^{1/2}$ are $2\times2$ matrices with unit determinant and positive spectrum, and Eq.~\eqref{eq:symplectic-gate} reads $S_\sigma=\Phi_S^{-1}\Phi_P^{1/2}\Phi_\sigma^{1/2}$. Equation~\eqref{eq:S-CH}, applied to $\Phi_S^{-2}$, gives $\Phi_S^{-1}=(\Phi_S^{-2}+I)/\sqrt{\Tr\Phi_S^2+2}$, because $\Tr\Phi_S^{-2}=\Tr\Phi_S^2$ when $\det\Phi_S^2=1$. Moreover, $\Phi_S^{-2}\Phi_P^{1/2}\Phi_\sigma^{1/2}=\Phi_P^{-1/2}\Phi_\sigma^{-1/2}$ is the complex conjugate of $\Phi_P^{1/2}\Phi_\sigma^{1/2}$ (Appendix~\ref{sec:thm2}), and $\Tr\Phi_S^2=\Tr(\Phi_P\Phi_\sigma)$. Hence
\begin{equation}
 S_\sigma=\frac{2\,\mathrm{Re}\bigl(\Phi_P^{1/2}\Phi_\sigma^{1/2}\bigr)}{\sqrt{2+\Tr(\Phi_P\Phi_\sigma)}},
 \label{eq:one-mode-S}
\end{equation}
valid for every one-mode pair.

Now apply Eq.~\eqref{eq:frame} with $F:=\diag(e^{r_P},e^{-r_P})$, which gives $V_P=\nu_PI$ and $V=\nu_\sigma\diag(e^{-2\delta},e^{2\delta})$. Since $F$ is diagonal, it commutes with the diagonal gate found below, which is therefore the same in the original frame. In the new frame the quadratic forms of the two states are $A_P=\beta_PI$ and $A_\sigma=\beta_\sigma\diag(e^{2\delta},e^{-2\delta})$, with $\nu=\frac12\coth(\beta/2)$ for each state. In terms of the Pauli matrices, $-i\Omega=\sigma_y$ and $\diag(e^{2\delta},e^{-2\delta})=\cosh2\delta\,I+\sinh2\delta\,\sigma_z$, so that $-i\Omega A_P=\beta_P\sigma_y$ and $-i\Omega A_\sigma=\beta_\sigma(\cosh2\delta\,\sigma_y+\sinh2\delta\,i\sigma_x)$. The matrices $\sigma_y$ and $\cosh2\delta\,\sigma_y+\sinh2\delta\,i\sigma_x$ square to the identity, so with $u:=\beta_P/2$ and $v:=\beta_\sigma/2$ the two roots are
\begin{equation}
 \Phi_P^{1/2}=\cosh u\,I+\sinh u\,\sigma_y,\qquad
 \Phi_\sigma^{1/2}=\cosh v\,I+\sinh v\,(\cosh2\delta\,\sigma_y+\sinh2\delta\,i\sigma_x).
 \label{eq:half-Phi}
\end{equation}
In their product, $\sigma_y$ and $i\sigma_x$ are purely imaginary, whereas $I$ and $\sigma_y\,i\sigma_x=\sigma_z$ are real. The real part is therefore
\begin{equation}
 \mathrm{Re}\bigl(\Phi_P^{1/2}\Phi_\sigma^{1/2}\bigr)=\kappa_0I+\kappa_z\sigma_z,\qquad
 \kappa_0:=\cosh u\cosh v+\sinh u\sinh v\cosh2\delta,\quad
 \kappa_z:=\sinh u\sinh v\sinh2\delta,
 \label{eq:alpha-e}
\end{equation}
and $\kappa_0>|\kappa_z|$ because $\cosh2\delta>|\sinh2\delta|$. By Eq.~\eqref{eq:one-mode-S}, $S_\sigma$ is proportional to this matrix, and $\det S_\sigma=1$ fixes the factor:
\begin{equation}
 S_\sigma=\frac{\kappa_0I+\kappa_z\sigma_z}{\sqrt{\kappa_0^2-\kappa_z^2}}=\diag(e^s,e^{-s}),\qquad \tanh s=\frac{\kappa_z}{\kappa_0}.
 \label{eq:S-diag}
\end{equation}
Dividing $\kappa_z$ and $\kappa_0$ by $\sinh u\sinh v$ and using $\coth u\coth v=4\nu_P\nu_\sigma=c$ gives Eq.~\eqref{eq:aligned-S}. Comparison with $\tanh\delta=\sinh2\delta/(1+\cosh2\delta)$ and $c>1$ gives $|s|\le|\delta|$. For misaligned axes, $S_\sigma$ is not diagonal.

Finally, the congruence $S_\sigma VS_\sigma^\top=\nu_\sigma\diag(e^{-2(r_\sigma-s)},e^{2(r_\sigma-s)})$ keeps $\nu_\sigma$ and gives $r_N=r_\sigma-s$, hence $\delta_N=\delta-s$. From Eq.~\eqref{eq:aligned-S},
\begin{equation}
 e^{2s}=\frac{1+\tanh s}{1-\tanh s}=\frac{c+e^{2\delta}}{c+e^{-2\delta}},\qquad
 e^{2\delta_N}=e^{2\delta}e^{-2s}=\frac{ce^{2\delta}+1}{c+e^{2\delta}},
 \label{eq:e2s}
\end{equation}
and $\tanh\delta_N=(e^{2\delta_N}-1)/(e^{2\delta_N}+1)=(c-1)(e^{2\delta}-1)/[(c+1)(e^{2\delta}+1)]=q\tanh\delta$.
\end{proof}

\begin{corollary}[Slope, saturation, and iteration]
\label{cor:aligned}
At fixed $\nu_P,\nu_\sigma>\frac12$, the activation is odd and strictly increasing, with slope $q$ at $\delta=0$, range $(-\frac12\ln c,\frac12\ln c)$, and $|\delta_N|\le q|\delta|$. Repeated ideal layers with a fixed template give $\tanh\delta_L=q^L\tanh\delta_0$ and $V_L\to(\nu_\sigma/\nu_P)V_P$: the only fixed point, $\delta=0$, has the template's shape and the input's symplectic eigenvalue.
\end{corollary}

\begin{proof}
All the statements follow from the form $\delta_N=\artanh(q\tanh\delta)$ of Eq.~\eqref{eq:S-activation}, in which $q$ depends only on $\nu_P$ and $\nu_\sigma$. The activation is odd because $\tanh$ and $\artanh$ are odd. Its derivative is
\begin{equation}
 \frac{\dd\delta_N}{\dd\delta}
   =\frac{q(1-\tanh^2\delta)}{1-q^2\tanh^2\delta}
   =\frac{c^2-1}{c^2+2c\cosh2\delta+1}\in(0,q],
 \label{eq:derivative}
\end{equation}
where the second form uses $\tanh^2\delta=(\cosh2\delta-1)/(\cosh2\delta+1)$; it is positive, equals $q$ at $\delta=0$, and decreases as $|\delta|$ grows. The activation is therefore strictly increasing, with slope $q$ at the origin, and integrating from $\delta=0$ gives $|\delta_N|\le q|\delta|$. As $\delta\to\pm\infty$, $\tanh\delta\to\pm1$ and $\delta_N\to\pm\artanh q=\pm\frac12\ln[(1+q)/(1-q)]=\pm\frac12\ln c$, which gives the range. For the iteration, each layer keeps $\nu_\sigma$ by Proposition~\ref{prop:aligned} and the template is fixed, so $q$ is the same in every layer and $\tanh\delta_L=q^L\tanh\delta_0$. Since $q<1$, $\delta_L\to0$, that is, $V_L\to\nu_\sigma\diag(e^{-2r_P},e^{2r_P})=(\nu_\sigma/\nu_P)V_P$, and $\delta=0$ is the only solution of $\tanh\delta=q\tanh\delta$.
\end{proof}

The aligned form is not a restriction in one mode. The symplectic matrix $F:=\sqrt{\nu_P}\,V_P^{-1/2}$, followed by a rotation, brings any one-mode pair to the form~\eqref{eq:aligned-data} with $r_P=0$, so Eq.~\eqref{eq:activation} holds for every one-mode input, with $|\delta|=\frac14\ln(\lambda_+/\lambda_-)$, where $\lambda_\pm=(\nu_\sigma/\nu_P)e^{\pm2|\delta|}$ are the eigenvalues of $V_P^{-1}V$. The curves of Fig.~\ref{fig:gaussian}(a) therefore depend on the template only through $\nu_P$, and for a thermal template $\delta=r_\sigma$, as used after Proposition~3 in the main text. Since $q\to1$ as $\nu_P\to\infty$, a hotter template weakens the contraction; Appendix~\ref{sec:hot} quantifies this limit. For aligned inputs, the gate squeezing $r_S:=|s|$ never exceeds $|\delta|$ and tends to it as $c\to1$, so the activation remains regular as $\nu\to\frac12$: a large gate squeezing reflects a large disagreement, not a singularity of the formula.

\subsection{Non-affinity and the affine limit}
\label{sec:hot}

This subsection proves the two statements that follow Proposition~3 in the main text: one-neuron readouts are not affine in the input covariance, and hot templates recover every affine readout as a uniform limit. Throughout, $\mathcal E=\id$.

For the first property, take $V_P=I$ and the inputs $V_1:=\diag(1/5,9/5)$ and $V_2:=\diag(9/5,1/5)$. Both have $\nu_\sigma=3/5$ and $e^{2|\delta|}=3$, and $c=12/5$ gives $q=7/17$, so Proposition~\ref{prop:aligned} yields $e^{2|\delta_N|}=41/27$. Their midpoint is $V_P$, which the neuron leaves unchanged. Hence
\begin{equation}
 N\!\left(\frac{V_1+V_2}{2}\right)=I,\qquad
 \frac{N(V_1)+N(V_2)}{2}=\frac{3}{10}\left(\frac{27}{41}+\frac{41}{27}\right)I=\frac{241}{369}\,I,
 \label{eq:nonaffine}
\end{equation}
so neither the covariance map nor the readout $\Tr N(V)$ is affine. Since $N$ is analytic in $V$ on the connected set of full-rank covariances, such a readout cannot be affine on any open set of inputs either.

For the second, let $\mathcal D$ be a compact set of full-rank covariances and $V_P=\nu_PI$ with $\nu_P\to\infty$. The argument has three steps. First, the matrix of the template approaches the identity: since $W_P=2i\nu_P\Omega$ is Hermitian with eigenvalues $\pm2\nu_P$, Eq.~\eqref{eq:cayley} gives $\Phi_P=I-2(W_P+I)^{-1}$ and
\begin{equation}
 \|\Phi_P-I\|=2\|(W_P+I)^{-1}\|=\frac{2}{2\nu_P-1}.
 \label{eq:hot}
\end{equation}
Second, the gate is the identity at that point: at $\Phi_P=I$, Eq.~\eqref{eq:symplectic-gate} gives $S_\sigma=\Phi_\sigma^{-1/2}\Phi_\sigma^{1/2}=I$ for every input. Third, the gate depends smoothly on $\Phi_P$, uniformly in the input. The principal square root is analytic on the matrices that have no eigenvalue on the closed negative real axis. The map $V\mapsto\Phi_\sigma$ is continuous on full-rank covariances, so the matrices $\Phi_\sigma$ with $V\in\mathcal D$ form a compact set, all with positive spectrum. At $\Phi_P=I$ the roots in Eq.~\eqref{eq:symplectic-gate} are those of $I$ and of $\Phi_\sigma$; by continuity of the spectrum, their arguments remain in the domain of analyticity for all $\Phi_P$ in a closed ball around $I$ and all $V\in\mathcal D$, and on this compact set the derivative of $S_\sigma$ with respect to $\Phi_P$ is bounded by a constant $C_{\mathcal D}$. The three steps give
\begin{equation}
 \|S_\sigma-I\|\le C_{\mathcal D}\,\|\Phi_P-I\|=O(\nu_P^{-1}),\qquad
 N(V)=S_\sigma VS_\sigma^\top=V+O(\nu_P^{-1}),
 \label{eq:hot-uniform}
\end{equation}
uniformly on $\mathcal D$, for any number of modes. Every affine readout $b+\Tr(LV)$ is therefore the uniform limit on $\mathcal D$ of the one-neuron readouts $b+\Tr[LN_{\nu_PI}(V)]$, while Eq.~\eqref{eq:nonaffine} shows that one-neuron readouts are not all affine: the neuron contains the affine model as a limit and strictly extends it.

In one mode the rate is explicit. For a thermal template every input is aligned and $\delta=r_\sigma$ (Appendix~\ref{sec:aligned}). With $1-q=2/(c+1)=1/(2\nu_P\nu_\sigma)+O(\nu_P^{-2})$ and $\partial_q\artanh(q\tanh r)|_{q=1}=\frac12\sinh2r$, Eq.~\eqref{eq:activation} gives
\begin{equation}
 r_N=r_\sigma-\frac{\sinh2r_\sigma}{4\nu_P\nu_\sigma}+O(\nu_P^{-2}),
 \label{eq:hot-onemode}
\end{equation}
uniformly for $r_\sigma$ in compact sets, which is the one-mode rate quoted in the main text: the gate squeezing $r_\sigma-r_N$ vanishes as $\nu_P^{-1}$.

\section{Readout classes and the measured-output simulation}
\label{sec:photonic}

\subsection{Proposition~3 and the reference rules}
\label{sec:readouts}

This subsection proves Proposition~3, identifies the two routes it leaves to non-affine decision functions, and derives the reference values quoted in the main text for affine and classical readouts of the input.

To prove Proposition~3, we follow the covariance through the network and show that each element, namely the preparation of the copies, the Gaussian channels, the measurements with fixed feedforward, and the readout, acts on it as an affine map. Let $k$ independent copies of a centered input with covariance $V$ enter the network with fixed ancillas. Their joint covariance, $V^{\oplus k}\oplus V_{\rm anc}$, is affine in $V$. An input-independent Gaussian channel acts as $V\mapsto XVX^\top+Y$, so compositions of such channels preserve affinity. A Gaussian measurement on some of the modes, with joint covariance $\bigl(\begin{smallmatrix}A&C\\C^\top&B\end{smallmatrix}\bigr)$, gives an outcome $m$ with covariance $M=B+\Gamma$; the measurement noise $\Gamma$ is independent of the system, so it adds only to the measured block. Conditioning gives covariance $A-CM^{-1}C^\top$ and mean $CM^{-1}m$, and after a displacement $-Gm$ with fixed gain $G$, the record-averaged covariance of the unmeasured modes is
\begin{equation}
 A-CM^{-1}C^\top+(CM^{-1}-G)M(M^{-1}C^\top-G^\top)=A-CG^\top-GC^\top+GMG^\top,
 \label{eq:fixed-feedforward}
\end{equation}
which is affine in the joint covariance; ideal homodyne detection is the restriction of this formula to the measured quadratures. Finally, the second moment of a quadrature at angle $\theta$, $\langle\hat x_\theta^2\rangle=u_\theta^\top V_{\rm out}u_\theta$ with $u_\theta:=(\cos\theta,\sin\theta)^\top$, is linear in the output covariance. An affine readout of exact second moments is therefore a composition of affine maps of $V$,
\begin{equation}
 g(V)=b+\Tr(LV),
 \label{eq:affine-score}
\end{equation}
which proves Proposition~3. A gain that depends on the unknown covariance, or a postselected record, falls outside this class. The class concerns the real-valued score: its threshold or logistic transform need not be affine, and other homodyne statistics are nonlinear in $V$ without any adaptive gate, such as $\mathbb E(x^4)=3v^2$ for a centered quadrature of variance $v$.

Proposition~3 leaves two ways of obtaining non-affine decision functions from Gaussian resources and an affine readout of second moments. One is a gate selected by the unknown input, as in the neuron, whose control copies set the gate through a nonlinear function of their homodyne record; the witness~\eqref{eq:nonaffine} places such a score outside the class~\eqref{eq:affine-score}. The other is postselection on measurement outcomes. The homodyne-postselected reference (PS) of Appendix~\ref{sec:window} realizes this second route: it couples each input copy to a squeezed ancilla and keeps the output only when a homodyne outcome on the ancilla falls within a learned finite window. The two routes are thus compared at equal numbers of copies.

An affine score cannot reproduce the detection label: $V_1$ and $V_2$ of Eq.~\eqref{eq:nonaffine} satisfy $\lambda_{\min}<\frac12$, whereas their midpoint $I$ does not, and an affine score positive at both endpoints is positive at their midpoint. The input law and the label are rotation invariant. Writing $L=aI+L_0$ with $L_0$ traceless and eigenvalues $\pm\ell$, the score of an input with symplectic eigenvalue $\nu$ and squeezing $r$ is $b+2a\nu\cosh2r-2\ell\nu\sinh2r\cos\phi$, with $\phi$ uniformly distributed, so the accuracy depends only on $b/a$ and $\ell/a$. A numerical maximization of the accuracy over these two parameters places the optimum at $\ell=0$, that is, at a threshold on the trace, $\Tr V\approx3.87$, with accuracy $58.8\%$, against $54.1\%$ for the majority class; the trained affine reference stays below this value.

For XOR, the same midpoint argument bounds every affine readout. The squeezed centers $\diag(0.121,2.972)$ and $\diag(2.972,0.121)$ have midpoint $1.5465\,I$, which lies on the segment joining the thermal centers $0.6\,I$ and $2.0\,I$. An affine score negative at both thermal centers is negative at that midpoint, so it cannot be positive at both squeezed centers. No affine readout of $V$ therefore classifies more than three of the four centers correctly, and a threshold on $\Tr V$ attains three. This is the bound $3/4$ quoted in the main text; on the continuous clouds the trained affine reference stays near it (Table~\ref{tab:measured-results}).

Nonlinear classical readouts of the input are not limited in this way: the detection label is quadratic in the second moments. Since $\lambda_1\lambda_2=\det V\geq\frac14$, the two eigenvalues cannot both lie below $\frac12$, and
\begin{equation}
 \lambda_{\min}(V)<\tfrac12
 \quad\Longleftrightarrow\quad
 \det V-\tfrac12\Tr V+\tfrac14<0,
 \label{eq:quadratic-label}
\end{equation}
because the left-hand side of the second inequality equals $(\lambda_1-\frac12)(\lambda_2-\frac12)$. The direct rule of the main text applies this test to the estimated covariance. A readout quadratic in the three moments can therefore represent the label exactly, whereas no affine readout can.

\subsection{Protocol}
\label{sec:datasets}

This subsection specifies the numerical simulation of Fig.~\ref{fig:gaussian}(c), following the protocol paragraph of the main text: tasks, copy accounting, measured features, training and selection, classical controls, and uncertainty. Everything here applies to all methods; the postselected reference has its own measurement model and search (Appendix~\ref{sec:window}).

\textit{Tasks.} Every centered one-mode Gaussian state has a covariance of the form
\begin{equation}
 V(r,\theta,\bar n)=
  (\bar n+\tfrac12)R_{\theta/2}
       \diag(e^{-2r},e^{2r})R_{\theta/2}^{\top},
 \qquad
 R_\varphi:=\begin{pmatrix}\cos\varphi&-\sin\varphi\\
                          \sin\varphi&\cos\varphi\end{pmatrix},
 \label{eq:data-param}
\end{equation}
with squeezing $r\ge0$, $\theta$ twice the angle of the principal axis, and thermal occupation $\bar n\ge0$; all inputs are promised to have zero mean. In squeezing detection, $r$, $\theta$, and $\bar n$ are independent and uniform on $[0,0.8]$, $[0,2\pi)$, and $[0,1.2]$, and the label is one exactly when $(\bar n+\frac12)e^{-2r}<\frac12$, that is, when $\lambda_{\min}(V)<\frac12$. The XOR task has four equally likely clusters, centered at $(r,\theta,\bar n)=(0,0,0.1)$, $(0,0,1.5)$, $(0.8,0,0.1)$, and $(0.8,\pi,0.1)$, the last two with label one; $r$ and $\bar n$ are replaced by the absolute value of the center plus Gaussian noise of standard deviation $0.08$, and $\theta$ is not jittered.

\textit{Data and numbers of copies.} Each task has ten independently trained seeds. Each seed uses 600 training, 600 validation, and 2000 test states. The same test states, with the measurement records appropriate to each method, serve all methods and all nine values of $T$,
\begin{equation}
 T\in\{300,900,3000,9000,30000,90000,300000,900000,3000000\},
 \label{eq:Tgrid}
\end{equation}
so the nine values of $T$ do not correspond to nine disjoint test sets. Models, hyperparameters, and the analysis plan are frozen before the test stream is opened.

\textit{Copy accounting.} The number $T$ counts every input copy used in a decision: control copies, measured output copies, and rejected postselection attempts. The homodyne settings are $\phi=0,\pi/4,\pi/2$. The two-neuron layer first uses $n$ copies per setting for a shared control estimate and then $m_j$ fresh copies per setting for branch $j$, so that
\begin{equation}
 T=3n+3m_1+3m_2,\qquad
 n=\frac{\alpha T}3,\quad
 m_1=\frac{(1-\alpha)\zeta T}3,\quad
 m_2=\frac{(1-\alpha)(1-\zeta)T}3,
 \label{eq:copies}
\end{equation}
with $\alpha\in\{0.2,0.4,0.6,0.8\}$ and $\zeta\in\{0.25,0.5,0.75\}$; all these counts are integers on the grid~\eqref{eq:Tgrid}. Each processed copy is measured once to produce features, so no further copy is involved. Computing $S(\hat V)\hat VS(\hat V)^\top$ from the control estimate would instead be a classical simulation of the neuron, which is efficient here and is what the direct rule exploits. The simulation therefore quantifies the resources needed to run the activation as a physical operation with a quantum output, not an advantage over classical processing of $\hat V$.

\textit{Measured features.} If $Q_\phi$ is the mean of $n_\phi$ squared outcomes at setting $\phi$, homodyne estimation of the covariance gives
\begin{equation}
 \hat V_{xx}=Q_0,\qquad \hat V_{pp}=Q_{\pi/2},\qquad
 \hat V_{xp}=Q_{\pi/4}-\tfrac12(Q_0+Q_{\pi/2}).
 \label{eq:tomography}
\end{equation}
For a centered Gaussian input, $Q_\phi\sim v_\phi\chi^2_{n_\phi}/n_\phi$ exactly, with $v_\phi:=u_\phi^\top Vu_\phi$; the settings use independent copies and no mean is fitted, so there is no $n_\phi-1$ correction and the estimate is not a Wishart sample. This sampling law sets the precision of the control (Appendix~\ref{sec:copies}). Only the control estimate is projected before the gates are computed: after symmetrization, its eigenvalues $\lambda_1,\lambda_2$ are clipped below at $10^{-6}$ and $c_0I$ is added, with
\begin{equation}
 c_0:=\max\Bigl\{0,\,
 \tfrac12\Bigl[\sqrt{(\lambda_1-\lambda_2)^2+4(0.501)^2}-\lambda_1-\lambda_2\Bigr]\Bigr\},
 \label{eq:projection}
\end{equation}
the smallest scalar shift that gives $\sqrt{\det\hat V_{\rm ctrl}}\geq0.501$. The floor keeps the Cayley transform away from its singularity at $\nu=\frac12$ (Appendix~\ref{sec:thm2}), at the price of a possible bias near purity. Branch $j$ then outputs the covariance $S_j(\hat V_{\rm ctrl})VS_j(\hat V_{\rm ctrl})^\top$. The simulator uses it only to draw fresh measured outcomes, which reach the classifier as the three reconstructed moments of each output, six features in all, without projection. Output records are independent conditionally on the shared control.

\textit{Training.}\label{sec:learning} Training is offline. For the labeled training and validation states, which the trainer prepares, the simulator generates the records that each candidate model would produce at the same $T$, with the sampling laws above; this is possible because the Gaussian sector is efficiently simulable. The model is then frozen and applied to the test inputs, whose copies are the only ones counted in $T$. An in situ training would instead consume $600T$ fresh input copies per feature evaluation; common random numbers stabilize the search but provide no additional measurements. Each neuron template has parameters $(r,\theta,\bar n)$, with $0\leq r\leq0.8$ and $0.01\leq\bar n\leq1.2$ in detection, $0\leq r\leq1.0$ and $0.01\leq\bar n\leq1.6$ in XOR, full-circle $\theta$, and $\bar n$ in logarithmic coordinates. A bounded multistart Nelder--Mead search in rescaled coordinates minimizes the mean logistic loss plus $0.005\|\mathbf w\|^2/600$, where $\mathbf w$ is the standardized slope vector. It uses three full-geometry starts with up to 180 evaluations each and one thermal-template start with up to 120, all at $\alpha=0.4$ and $\zeta=0.5$; the two best full candidates and the thermal one are then evaluated on the whole allocation grid. One start may reuse the geometry selected at the previous value of $T$, without test data. These searches do not certify a global optimum, and the bounds restrict only the QBayes layer: the classical controls carry no constraint beyond the $L_2$ penalty.

\textit{Readout and selection.} Every method uses the same classifier: an affine score of its declared features, learned by regularized logistic regression on features standardized with training statistics; for second-moment features it is $g=b+\sum_j\Tr(L_j\hat V_j)$, Eq.~\eqref{eq:affine-score}. The penalty is chosen from $\{10^{-4},10^{-3},10^{-2},10^{-1},1,10\}$, and validation compares a zero threshold with one fitted on the training data. Selection of geometry, allocation, penalty, and threshold maximizes validation accuracy, with validation log loss as the tie-breaker; test labels are never used. All learned methods thus share the training, validation, and test states, the number of copies $T$, and the readout training and selection, and differ only in the features presented to the readout.

\textit{Classical controls.} Two controls spend all $T$ copies on measuring the input, equally split over the three settings. The affine reference receives the unprojected three moments; besides logistic fits, its search tries 512 random and ten fixed directions with thresholds fitted on training data, and the eight best reach validation. The direct rule applies $\lambda_{\min}(\hat V)<\frac12$ in detection, which by Eq.~\eqref{eq:quadratic-label} is the label criterion applied to the estimate. In XOR it applies the anisotropy test $|\hat V_{xx}-\hat V_{pp}|>(\hat V_{xx}+\hat V_{pp})/2$; for axes along $x$ or $p$, $|V_{xx}-V_{pp}|/(V_{xx}+V_{pp})=\tanh2r$, so the test thresholds the squeezing at $r=\frac12\artanh\frac12\simeq0.275$, between the unsqueezed and the squeezed clouds. Both rules apply to the estimated covariance a criterion defined for the true one.

\textit{Uncertainty.} Reported accuracies average the ten seeds, each evaluated on 2000 test states. The 95\% intervals use 5000 hierarchical bootstrap replicates that resample seeds and then test states within each selected seed. They are pointwise, one for each method and each value of $T$; an interval that collapses at 100\% means that no error occurred among the 20\,000 test decisions.

\subsection{Homodyne-postselected reference (PS)}
\label{sec:window}

The homodyne-postselected reference (PS) realizes the second route left by Proposition~3. It uses the same Gaussian resources as the QBayes layer, namely squeezed light, passive optics, and homodyne detection, but replaces the state-dependent gate by postselection. This subsection defines it, identifies the origin of its nonlinearity, and specifies how its finite-sample records are generated.

\textit{Model.} A PS model has one or two fixed branches. In each branch, every attempted input copy is mixed with a pure squeezed-vacuum ancilla of covariance $V_a:=\frac12\diag(e^{-2s_a},e^{2s_a})$ by the passive symplectic matrix
\begin{equation}
 B_{\vartheta,\varphi}:=
 \begin{pmatrix}
 \cos\vartheta\, I&\sin\vartheta\, R_\varphi\\
 -\sin\vartheta\, R_\varphi^\top&\cos\vartheta\, I
 \end{pmatrix},\qquad
 B_{\vartheta,\varphi}(V\oplus V_a)B_{\vartheta,\varphi}^\top
   =:\begin{pmatrix}A&C\\C^\top&D_a\end{pmatrix},
 \label{eq:PSblocks}
\end{equation}
with mixing angle $\vartheta$ and phase $\varphi$. The ancilla quadrature $X_a:=u_\chi^\top\hat{\mathbf r}_a$ is then measured, and the attempt is accepted when $|X_a|\leq w$. The half-width $w$ is absolute and is learned before the test; it is not rescaled by the input-dependent variance of $X_a$. On acceptance, the data mode is measured at one of the three homodyne settings $\phi$ of Appendix~\ref{sec:datasets}. Each branch thus has five parameters, $(\vartheta,\varphi,s_a,\chi,w)$. A two-branch model splits the attempts with $\zeta\in\{0.25,0.5,0.75\}$, and a one-branch model uses all $T$ attempts, divided equally among the settings. Every attempt consumes one input copy and one squeezed ancilla, and counts towards $T$ whether it is accepted or not.

\textit{Accepted statistics.} Its nonlinearity comes from conditioning on acceptance. The measured data quadrature $X_\phi$ and $X_a$ are jointly Gaussian, with variances $a_\phi:=u_\phi^\top Au_\phi$ and $d:=u_\chi^\top D_au_\chi$ and covariance $c_\phi:=u_\phi^\top Cu_\chi$. An accepted outcome can therefore be written as
\begin{equation}
 X_\phi=\frac{c_\phi}{\sqrt d}\,Z
       +\sqrt{a_\phi-c_\phi^2/d}\;Z',\qquad
 Z\sim\mathcal N(0,1)\big|_{|Z|\leq\eta},\quad
 Z'\sim\mathcal N(0,1),\quad
 \eta:=\frac{w}{\sqrt d},
 \label{eq:truncated}
\end{equation}
with $Z$ and $Z'$ independent; $d$ enters this sampling law, not the acceptance device. Each attempt is accepted with probability $p_{\rm acc}=\operatorname{erf}(\eta/\sqrt2)$, so $L_\phi$ attempts at setting $\phi$ give $K_\phi\sim\operatorname{Binomial}(L_\phi,p_{\rm acc})$ accepted outcomes, whose mean square is the raw second moment when $K_\phi>0$. Conditioning is what makes these statistics non-affine:
\begin{equation}
 \mathbb E(X_\phi^2\mid\text{accepted})
 =a_\phi-\frac{c_\phi^2}{d}\big[1-m_2(\eta)\big],\qquad
 m_2(\eta):=\mathbb E(Z^2\mid |Z|\leq\eta)<1,
 \label{eq:PS-moment}
\end{equation}
which depends on $V$ through $c_\phi^2/d$ and through $\eta=w/\sqrt d$, as does $p_{\rm acc}$. As $w\to\infty$ the conditioning disappears and the moment reduces to $a_\phi$, which is affine. As $w\to0$ it tends to the conditional variance $a_\phi-c_\phi^2/d$, while the acceptance probability vanishes, so that at finite $T$ a narrow window leaves few accepted copies. The learned window balances nonlinearity against the number of accepted copies.

\textit{Finite records.} The accepted ensemble is not Gaussian: by Eq.~\eqref{eq:truncated}, the fourth cumulant of $X_\phi$ is $(c_\phi/\sqrt d)^4$ times that of the truncated variable $Z$, which need not vanish, so finite-sample moments cannot be drawn from a Gaussian surrogate with the same covariance. For $0<K_\phi<64$ we sample the truncated-normal values of $Z$ and draw the Gaussian residual sum from its conditional noncentral $\chi^2$ law. For larger counts we invert the exact characteristic function $\Psi(t)^{K_\phi}$ of the sum of the $K_\phi$ accepted squares. With $\tilde X_\phi:=X_\phi/\sqrt{a_\phi}$ and $\varepsilon_\phi:=1-c_\phi^2/(a_\phi d)$, the fraction of the variance $a_\phi$ that is uncorrelated with the ancilla, Gaussian integration over $Z'$ and then over the truncated $Z$ gives
\begin{equation}
 \Psi(t):=\mathbb E(e^{it\tilde X_\phi^2}\mid |Z|\leq\eta)
 =\frac{1}{\sqrt{1-2it}}\,
 \frac{\operatorname{erf}\!\left[
  \frac{\eta}{\sqrt2}
  \sqrt{\frac{1-2it}{1-2it\,\varepsilon_\phi}}\right]}
 {\operatorname{erf}(\eta/\sqrt2)},
 \label{eq:cf}
\end{equation}
with branches chosen continuously from $t=0$. The standardized distribution is inverted on 1024 Fourier points over $\pm16$ standard deviations.

\textit{Features.} Each branch supplies seven readout features: the three output moments reconstructed with Eq.~\eqref{eq:tomography}, its observed acceptance fraction, and three indicators of settings with $K_\phi=0$, for which the missing raw moment is set to zero. If no attempt is accepted anywhere, the decision is the majority class of the seed's training data, and the input stays in the test denominator.

\textit{Search.} The branch parameters range over $\vartheta\in[0,\pi/2]$, $\varphi\in[0,2\pi]$, $\chi\in[0,\pi]$, $|s_a|\leq0.8$ in detection and $|s_a|\leq1.0$ in XOR, and $w\in[\sqrt2/100,2\sqrt2]$, from $0.02$ to $4$ vacuum standard deviations, searched in $\ln w$. One- and two-branch geometries each receive three starts with up to 180 evaluations, and for each number of branches the two best candidates proceed to readout fitting and validation as in Appendix~\ref{sec:learning}. During the geometry search only, a Cornish--Fisher approximation built from the first four cumulants of the second-moment statistic accelerates the evaluations; readout fitting, validation, and test use the exact samplers above.

\suppressfloats[t]
\subsection{Results}
\label{sec:results}

Table~\ref{tab:measured-results} lists the data of Fig.~\ref{fig:gaussian}(c): the mean test accuracy of each method at the nine values of $T$ in both tasks, with pointwise 95\% intervals. The paragraphs below compare the QBayes layer with the reference rules, document the gate squeezing quoted in the Realizability paragraph of the main text, and give the parameters of panels (a) and (b).

\begin{table*}[b]
\caption{Mean test accuracy in percent, with pointwise 95\% hierarchical-bootstrap intervals in brackets, for ten trained seeds and 2000 test states per seed. These are the data of Fig.~\ref{fig:gaussian}(c). All methods use the total number of input copies $T$ of Appendix~\ref{sec:datasets}.}
\label{tab:measured-results}
\centering\footnotesize
\begin{tabular*}{\textwidth}{@{\extracolsep{\fill}}rllll@{}}
\toprule
$T$ & Two-neuron layer $N$ & PS & Affine reference & Direct rule\\
\midrule
\multicolumn{5}{@{}l}{\textit{Squeezing detection}}\\
$3\times10^{2}$ & 64.140\,[63.010,\,65.210] & 63.185\,[61.820,\,64.360] & 57.345\,[56.215,\,58.510] & 84.195\,[83.510,\,84.880]\\
$9\times10^{2}$ & 70.995\,[69.725,\,72.300] & 73.700\,[72.740,\,74.705] & 57.510\,[56.310,\,58.820] & 89.525\,[88.955,\,90.095]\\
$3\times10^{3}$ & 79.015\,[78.310,\,79.750] & 81.290\,[80.420,\,82.130] & 57.705\,[56.580,\,59.000] & 93.495\,[92.995,\,93.970]\\
$9\times10^{3}$ & 86.340\,[85.630,\,87.040] & 84.850\,[84.080,\,85.600] & 57.595\,[56.495,\,58.850] & 96.140\,[95.770,\,96.485]\\
$3\times10^{4}$ & 91.305\,[90.675,\,91.940] & 86.525\,[85.960,\,87.105] & 57.920\,[56.915,\,59.015] & 97.855\,[97.550,\,98.140]\\
$9\times10^{4}$ & 93.955\,[93.505,\,94.410] & 86.750\,[86.140,\,87.350] & 57.660\,[56.640,\,58.845] & 98.900\,[98.695,\,99.100]\\
$3\times10^{5}$ & 95.110\,[94.680,\,95.525] & 87.820\,[87.125,\,88.515] & 57.785\,[56.825,\,58.830] & 99.285\,[99.125,\,99.430]\\
$9\times10^{5}$ & 95.380\,[94.940,\,95.810] & 87.855\,[87.235,\,88.465] & 57.995\,[56.980,\,59.060] & 99.535\,[99.415,\,99.650]\\
$3\times10^{6}$ & 95.690\,[95.210,\,96.140] & 88.080\,[87.255,\,88.870] & 57.620\,[56.635,\,58.760] & 99.725\,[99.630,\,99.815]\\
\addlinespace
\multicolumn{5}{@{}l}{\textit{XOR clouds}}\\
$3\times10^{2}$ & 86.065\,[83.115,\,88.835] & 92.305\,[91.765,\,92.820] & 74.395\,[73.640,\,75.165] & 99.730\,[99.615,\,99.835]\\
$9\times10^{2}$ & 97.485\,[97.140,\,97.810] & 98.440\,[97.945,\,98.880] & 74.245\,[73.240,\,75.145] & 99.955\,[99.895,\,99.995]\\
$3\times10^{3}$ & 99.645\,[99.445,\,99.800] & 99.915\,[99.860,\,99.960] & 74.260\,[73.270,\,75.170] & 99.960\,[99.925,\,99.985]\\
$9\times10^{3}$ & 99.965\,[99.920,\,99.995] & 99.995\,[99.975,\,100.000] & 74.380\,[73.565,\,75.185] & 99.960\,[99.920,\,99.990]\\
$3\times10^{4}$ & 99.995\,[99.975,\,100.000] & 100.000\,[100.000,\,100.000] & 74.400\,[73.545,\,75.250] & 99.965\,[99.930,\,99.990]\\
$9\times10^{4}$ & 100.000\,[100.000,\,100.000] & 100.000\,[100.000,\,100.000] & 74.490\,[73.620,\,75.300] & 99.975\,[99.945,\,99.995]\\
$3\times10^{5}$ & 99.980\,[99.930,\,100.000] & 100.000\,[100.000,\,100.000] & 74.365\,[73.455,\,75.210] & 99.975\,[99.945,\,99.995]\\
$9\times10^{5}$ & 99.985\,[99.960,\,100.000] & 100.000\,[100.000,\,100.000] & 74.400\,[73.540,\,75.245] & 99.975\,[99.945,\,99.995]\\
$3\times10^{6}$ & 100.000\,[100.000,\,100.000] & 100.000\,[100.000,\,100.000] & 74.240\,[73.245,\,75.120] & 99.975\,[99.945,\,99.995]\\
\bottomrule
\end{tabular*}
\end{table*}

\textit{Affine reference.} In detection the QBayes layer exceeds the affine reference for every $T$; at $T=3\times10^6$ it reaches $95.69\%$ against $57.62\%$, and the affine reference stays between $57.3\%$ and $58.0\%$ for all $T$, below the maximum of $58.8\%$ found in Appendix~\ref{sec:readouts}. In XOR the affine reference stays at $74.2$--$74.5\%$, near the bound $3/4$ of the same subsection, whereas the QBayes layer reaches $97.5\%$ at $T=900$ and at least $99.98\%$ from $T=3\times10^4$ on.

\textit{Postselected reference.} The ordering of the two nonlinear routes, the QBayes layer and PS, depends on $T$. In detection, PS is more accurate at $T=900$ and $3\times10^3$, the two are compatible at $T=300$, and the QBayes layer is more accurate from $T=9\times10^3$ on, with $95.69\%$ against $88.08\%$ at $T=3\times10^6$. In XOR, PS is more accurate up to $T=3\times10^3$, by $6.24$ points at $T=300$, and both reach at least $99.98\%$ from $T=3\times10^4$ on. The direct rule, which applies the known label criterion to an estimate built from all $T$ copies, is the most accurate method in detection for every $T$, with $99.73\%$ at $T=3\times10^6$.

\textit{Gate squeezing.} The gates of the trained layers are computed from the projected control estimate, $S_j(\hat V_{\rm ctrl})$, so their squeezing $r_S=\ln s_{\max}$, with $s_{\max}$ the largest singular value, varies from decision to decision; each decision is assigned the larger of its two gates, which is the value a squeezer must reach. Over the 20\,000 test decisions at each $T$, the largest value is $r_S=2.3799$, or $20.67$~dB, in detection at $T=300$; in XOR it is $20.56$~dB, also at $T=300$. Values near $20$~dB occur only at the smallest values of $T$, where the control estimate is noisiest: from $T=3\times10^4$ in detection and from $T=900$ in XOR the maximum stays below $14.4$~dB. For every $T$ the median lies between $2.3$ and $7.4$~dB, and the 95th percentile below $15.3$~dB.

\textit{Limited squeezing.} To test whether the largest gates are needed, the frozen models were evaluated again with every gate $S=O_1\diag(e^{r_S},e^{-r_S})O_2$, where $O_1$ and $O_2$ are rotations, replaced by $O_1\diag(e^{r},e^{-r})O_2$ with $r:=\min(r_S,r_{\rm cap})$. The capped gate is again symplectic, and gates below the cap are unchanged. Nothing is retrained, and the test states, the control estimates, and the random numbers of the output measurements are those of Table~\ref{tab:measured-results}, so that without a cap every decision is reproduced; changes of mean accuracy are given in percentage points, with paired 95\% intervals. A 15~dB cap changes the mean accuracy by $-0.11$ to $+0.22$ points, with all intervals between $-0.40$ and $+0.37$ points, and the accuracy of a single seed by at most $0.60$ points in detection and $1.25$ points in XOR; it changes no decision for $T\geq3\times10^4$ in detection or $T\geq900$ in XOR, where no gate exceeds it. A 10~dB cap changes at most three of the 20\,000 decisions for $T\geq3\times10^4$ in detection, with mean changes between $0$ and $+0.015$ points, but costs $3.6$--$4.2$ points for $T\leq3\times10^3$ and $0.47$ points at $T=9\times10^3$; in XOR it costs $7.59$ points at $T=300$, with the interval $[-14.9,-1.9]$ because a single seed loses $32.45$ points, and at most $0.02$ points from $T=900$ on. A 15~dB squeezer therefore reproduces the mean accuracies of Table~\ref{tab:measured-results} within $0.22$ points for every $T$, and a 10~dB squeezer reproduces them within $0.02$ points from $T=3\times10^4$ in detection and from $T=900$ in XOR.

\textit{Assumptions.} Equal $T$ does not equalize hardware: PS consumes one squeezed ancilla per attempted copy, whereas the QBayes layer applies an input-dependent squeezer to its processed copies, without postselection. The simulations assume ideal Gaussian operations, homodyne detectors, and calibration; optical loss, detector inefficiency, and actuator errors are not included. The comparisons therefore characterize the frozen models under these assumptions; they establish neither an advantage over classical nonlinear processing of the estimated covariance nor an ordering of depth and width.

\textit{Panels (a) and (b).} Panel~(a) of Fig.~\ref{fig:gaussian} evaluates Proposition~\ref{prop:aligned} for the template $r_P=0.4$, $\bar n_P=0.5$, so that $\nu_P=1$, and the input occupations $\bar n=0.01$, $0.1$, $0.3$, and $1$; it involves no training. Panel~(b) is a noiseless illustration with a fixed two-neuron model, which is not one of the models trained for panel~(c). Its templates are $(r,\theta,\bar n)=(0.149,3.141,0.960)$ and $(0.169,3.139,0.637)$, and its logistic readout of the six output moments is evaluated with exact covariances and averaged over 48 axis orientations. The contour at $1/2$ meets $r=0$ at $\bar n\simeq0.17$, so nearly empty thermal states are classified as squeezed. The gray line is the trace threshold $\Tr V=3.87$, the most accurate affine threshold of Appendix~\ref{sec:readouts}.

\bibliographystyle{apsrev4-2}

\twocolumngrid
\bibliography{references}

\end{document}